\documentclass[
    aps,
    twocolumn,
    superscriptaddress,
    longbibliography,
]{revtex4-2}
\usepackage[T1]{fontenc}
\usepackage[english]{babel}
\usepackage[utf8]{inputenc}
\usepackage{siunitx}
\usepackage{soul}
\usepackage{lipsum}
\usepackage{rotating}
\usepackage{multirow}
\usepackage{booktabs}
\usepackage{pifont}

\usepackage{ifthen}
\usepackage{tikz}
\usetikzlibrary{arrows}
\usetikzlibrary {arrows.meta}
\usetikzlibrary{arrows,decorations.pathmorphing}
\usetikzlibrary{calc}
\usepackage{empheq}
\usepackage{amsmath,amssymb,amsfonts}
\usepackage{color}
\usepackage{xcolor}
\usepackage{graphicx}
\graphicspath{{Images/}}
\usepackage{placeins}
\usepackage{physics}
\usepackage{float}
\usepackage[normalem]{ulem}
\usepackage{tabularx}
\usepackage{array}
\usepackage{bm}
\usepackage{comment}
\usepackage{booktabs}
\usepackage{longtable}

\usepackage{fancyhdr}
\renewcommand{\selectlanguage}[1]{}

\usepackage[
	colorlinks=true,
	linkcolor=blue,
	urlcolor=blue,
	citecolor=blue
]{hyperref}

\newcommand{\dtuelectro}{
    Department of Electrical and Photonics Engineering, Technical University of Denmark,
    2800 Kgs. Lyngby,
    Denmark
}

\newcommand{\dtuconst}{
   Department of Civil and Mechanical Engineering,
   Technical University of Denmark,
   2800 Kgs. Lyngby,
   Denmark
}

\newcommand{\wgt}{\zeta}
\newcommand{\Dlin}{\mathcal{D}^{\mathrm{lin}}}

\newcommand{\Dzp}{\mathcal{D}^{\mathrm{zp}}}
\newcommand{\apptitle}[1]{\texorpdfstring{\textbf{\MakeTextUppercase{#1}}}{#1}}

\begin{document}

\title{
Enhanced photon indistinguishability in nanopost single-photon sources through shape optimization for reduced phonon coupling
}

\author{Christine Pepke Gunnarsson}
\email{cpepe@dtu.dk}
\affiliation{\dtuelectro}

\author{José Ferreira Neto}
\affiliation{\dtuelectro}

\author{Elizaveta Semenova}
\affiliation{\dtuelectro}

\author{Niels Gregersen}
\affiliation{\dtuelectro}

\author{Rasmus E. Christiansen}
\affiliation{\dtuconst}

\date{\today}

\begin{abstract} 
Indistinguishable single-photon sources are critical for quantum communication networks. Yet, achieving near-unity indistinguishability in nanopost single-photon sources remains challenging due to thermomechanical decoherence, which persists even at cryogenic temperatures. Indistinguishability is jointly dictated by optical and mechanical properties, with device performance set by the interplay between optical confinement and exciton--phonon coupling. Here, we examine to what extent shape optimization of the nanocavity cross section, targeting the coupling between the quantum dot and the structure's first longitudinal vibrational mode, can suppress this decoherence channel without compromising the optical response. We demonstrate that appropriately chosen geometric modifications can simultaneously enhance spontaneous emission control and reduce the detrimental effect of phonons. More generally, our results show that suppression of the dominant longitudinal mode alone does not necessarily improve photon indistinguishability, highlighting the intrinsically multimode nature of thermomechanical decoherence in nanopost single-photon sources.
\end{abstract}

\maketitle
\thispagestyle{empty}
 
\section{Introduction}

Future photonic quantum communication networks require single-photon sources that combine high purity and collection efficiency with near-unity indistinguishability \cite{couteau_applications_2023, lodahl_quantum-dot_2018}. Semiconductor quantum dots embedded in nanophotonic structures have earned their place as leading candidates for this purpose, with nanopost-based devices demonstrating high collection efficiencies and highly indistinguishable photon emission \cite{claudon_highly_2010, senellart_high-performance_2017, kotal_nanowire_2021, jacobsen_performance_2023, holewa_solidstate_2025}. Despite these advances, thermally excited mechanical vibrations, to which the quantum dot remains coupled even at cryogenic temperatures, still limit the achievable two-photon indistinguishability.
This coupling between quantum-dot excitons and thermally populated mechanical modes gives rise to dephasing, thereby degrading photon coherence. Consequently, suppressing the quantum-dot--phonon coupling has become a central goal in the design of nanophotonic single-photon sources. 

Several methods have been proposed to mitigate this thermomechanical decoherence and to restore photon indistinguishability \cite{tighineanu_phonon_2018,dreesen_suppressing_2019,artioli_design_2019}.
Tighineanu \textit{et al.}\ showed that the phonon-induced decoherence of quantum dots strongly depends on the dimensionality of the host structure due to the modified phonon density of states \cite{tighineanu_phonon_2018}, establishing the mechanical environment as a tunable design parameter. Subsequently, Dree{\ss}en \textit{et al.}\ analyzed nanobeam waveguides, where the addition of a low-index cladding both preserved optical confinement and attenuated the decoherence \cite{dreesen_suppressing_2019}. Artioli \textit{et al.}\ investigated phonon-limited indistinguishability in nanowire single-photon sources and identified low-frequency mechanical modes as the dominant source of spectral broadening, outlining several device architectures that substantially diminish quantum-dot--phonon coupling while maintaining optical performance \cite{artioli_design_2019}. Experimentally, the first Hong--Ou--Mandel measurements on a quantum dot in a nanopost cavity yielded a photon wave packet overlap of 46\%, with thermomechanical noise highlighted as a potentially significant source of indistinguishability loss \cite{gaignard_indistinguishable_2026}. 

In this paper, we explore shape optimization through both inverse design and manual tuning, two approaches that have emerged as powerful tools for tailoring nanophotonic devices \cite{jensen_topology_2011, molesky_inverse_2018, christiansen_inverse_2021}. Specifically, we address whether reshaping the nanopost can reduce the coupling to mechanical vibrations while retaining the strong optical confinement required for efficient light--matter interaction.
In contrast to previous studies, which focused on engineering the material surrounding the structure and the way the structure is mechanically anchored or decoupled, the present work directly redesigns the nanopost geometry itself. Such an approach is compatible with existing phonon-engineering strategies \cite{tighineanu_phonon_2018, dreesen_suppressing_2019, artioli_design_2019, iles-smith_phonon_2017} and could be combined with them to achieve further improvements. Our study should be viewed as a proof-of-principle investigation of shape optimization for phonon engineering. The focus is not only on deriving optimal nanopost geometries but also on assessing whether geometric degrees of freedom can be used to manipulate thermomechanical decoherence, as well as identifying the physical limitations of a single-mode optimization strategy.

This paper is organized as follows: Section~\ref{sec:method} presents the shape optimization framework, introducing the indistinguishability model, the optimization objective, and the optical and resonance response constraints. Section~\ref{sec:results} reports the results for the different nanopost geometries, followed by a discussion of their broader implications for the design of single-photon nanophotonic sources in Section~\ref{sec:discussion}. To gain further insight into the interplay between mechanical coupling and optical emission, we also employ a linearized description of the indistinguishability loss. Concluding remarks are given in Section~\ref{sec:conclusion}. The Appendices provide further details on the indistinguishability model and objective derivation, along with additional geometry results.

\section{Shape Optimization Approach}
\label{sec:method}

\begin{figure}[t]
    \centering
    \includegraphics[width=\linewidth]{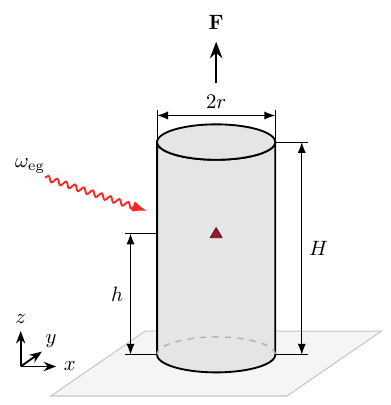}
    \caption{Reference geometry used in the simulations, consisting of a GaAs nanopost with an embedded InAs quantum dot (dark red triangle) positioned on the symmetry axis. The vibrational response of the structure is excited by an external force \textbf{F} (numerical probe only), while its optical response is evaluated under excitation by an electromagnetic field at frequency $\omega_{\mathrm{eg}}$. The nanopost is surrounded by air and mechanically clamped at the bottom $x$-$y$ plane.}
    \label{fig:nanopost}
\end{figure}

We develop a shape optimization framework aimed at increasing photon indistinguishability by reducing phonon-induced decoherence through the geometrical redesign of nanopost single-photon sources. All simulations are performed using the finite-element method (FEM) in \textsc{\footnotesize{COMSOL}} Multiphysics \cite{Comsol}. As a starting point, we consider a reference GaAs nanopost ($n = 3.46$) with an embedded self-assembled InAs quantum dot, surrounded by air, based on previously studied designs
\cite{artioli_design_2019, jacobsen_performance_2023, FerreiraNeto2024}. The nanopost has a total height of $H=465$~nm and a radius of $r=119$~nm, as sketched in Fig.~\ref{fig:nanopost}. The quantum dot is positioned at a height of $h=265$~nm, corresponding to the second antinode of the optical field and the position yielding maximum Purcell enhancement in the reference design \cite{FerreiraNeto2024}. In the electromagnetic simulations, the quantum dot is modeled as a point electric dipole emitting at a wavelength of 930~nm, corresponding to an exciton frequency of $\omega_{\mathrm{eg}}/2\pi\approx322$~THz. The bare nanopost features a Purcell factor of 4.83 and a photon indistinguishability of 0.977, computed as outlined in the following.

\begin{figure}[t]
    \centering
    \includegraphics[width=\linewidth]{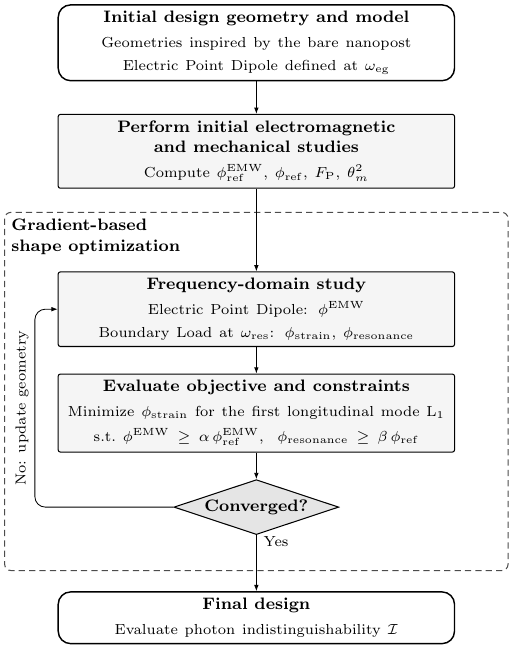}
    \caption{Flowchart of the shape optimization algorithm.}
    \label{fig:flowchart}
\end{figure}

The optimization combines electromagnetic and mechanical FEM simulations, as summarized in the flowchart of Fig.~\ref{fig:flowchart}. 
First, the electromagnetic simulations are used to determine the optical mode profile. In addition, simulations with a point dipole source are used to extract the power radiated by the dipole, given by the time-averaged Poynting flux through a surface enclosing the quantum dot, which yields the Purcell factor $F_{\mathrm{P}}$ relative to emission in a bulk medium.

Mechanical eigenmode calculations are also performed for the initial, free-standing nanopost, which is singly clamped at the bottom.  From these simulations, for each of the first 101 eigenmodes, with $m$ denoting the mode number, we extract the angular eigenfrequency $\omega_m$, the maximum displacement $u_m^{\max}$ on the top facet of the nanopost, the effective mass $m_m^{\mathrm{eff}}$, and the primary strain components ($\varepsilon_{\mathrm{xx}}$, $\varepsilon_{\mathrm{yy}}$, $\varepsilon_{\mathrm{zz}}$) evaluated at the position of an on-axis quantum dot. These eigenmode calculations provide the mechanical mode parameters used to characterize the coupling to the quantum dot and motivate the choice of the target mechanical mode. The eigenmode data for all geometries investigated in this work are included in the Supplemental Material (SM). Vibrational modes can be flexural (F), longitudinal (L), or torsional (T) in character. 

The shape optimization is performed in two dimensions using a partial differential equation (PDE)-based smoothing approach. The design variables are applied to the boundaries selected for optimization. Depending on the geometry, these boundaries correspond either to the outer boundary of the nanopost or to the boundaries of internal holes. The resulting displacement fields are smoothed by the PDEs and used to deform the geometry. At the top and bottom boundaries, the out-of-plane displacement is constrained, while the in-plane displacements are allowed. All displacement components are fixed in the region surrounding the quantum dot. No symmetry constraints are imposed, allowing for asymmetric deformations. The optimized two-dimensional geometries are subsequently extruded to three dimensions for the full simulations.  

The subsequent shape optimization is based on frequency-domain simulations of both the electromagnetic and mechanical responses. The mechanical response, excited by an external force \textbf{F}, is evaluated using a frequency-domain proxy to quantify the strain-induced coupling to the quantum dot. Meanwhile, the electromagnetic simulations ensure that the optical properties required to enhance single-photon generation are maintained. The nanopost geometry is optimized by modifying the $x$-$y$ cross section to reduce phonon coupling while preserving the optical properties required to enhance single-photon generation. The resulting objective function therefore serves as a proxy for the photon indistinguishability, which is ultimately evaluated using the full phonon-decoherence model.
After the shape optimization, the Purcell factor and the first 101 mechanical eigenmodes are recalculated for the optimized nanopost geometry. The resulting Purcell factor and mechanical eigenmode parameters are then used to calculate the photon indistinguishability of the optimized structure, using the model described below.

The photon indistinguishability depends on the coupling to all mechanical modes supported by the nanopost. Incorporating the full vibrational spectrum directly into the optimization would, however, require solving a large-scale multiparameter eigenvalue problem, which entails a substantially larger numerical effort than targeting a single mode. As a first step, we therefore adopt a targeted optimization strategy motivated by previous theoretical studies \cite{artioli_design_2019, FerreiraNeto2024}, which identified the lowest-order modes as the dominant source of phonon-induced decoherence. This single-mode optimization is expected to improve photon indistinguishability, provided that the geometrical modification does not significantly increase the coupling to other mechanical modes. The coupling parameters of all relevant vibrational modes are evaluated both before and after optimization.

For an on-axis emitter, symmetry decouples flexural modes from the quantum dot, rendering their contribution negligible \cite{artioli_design_2019, FerreiraNeto2024} for the bare nanopost. Conversely, longitudinal modes generate substantial strain at the emitter position, with the first longitudinal mode L$_1$ providing the leading contribution. As confirmed by the mode-coupling analysis, L$_1$ exhibits the largest coupling among the vibrational modes considered, which justifies adopting its suppression as the optimization target.

\subsection*{Indistinguishability model}
\label{sec:IndisModel}
We evaluate the two-photon indistinguishability for an initially excited emitter and a perfectly antibunched photon output \cite{kiraz_quantum-dot_2004, tighineanu_phonon_2018, artioli_design_2019, FerreiraNeto2024, neto_photonic_2025}
\begin{equation}
\mathcal{I} = \Gamma \int_{0}^{\infty} \mathrm{d}t\, e^{-\Gamma t} \lvert P(t) \rvert^{2}.
\label{eq:indis}
\end{equation}
Here, $\Gamma$ is the Purcell-enhanced emission rate
\begin{equation}
\Gamma = F_{\mathrm{P}}\,\Gamma_{\mathrm{Bulk}},
\label{eq:Gamma}
\end{equation}
with $\Gamma_{\mathrm{Bulk}}=1/\tau_{\mathrm{Bulk}}$ the bulk emission rate and $\tau_{\mathrm{Bulk}}=1$~ns the assumed emitter lifetime. Phonons enter through the coherence function of the quantum dot, $P(t)=e^{\Phi(t)}$. In the independent boson model, the phonon propagator $\Phi(t)$ is determined by the angular eigenfrequencies $\omega_m$ of the mechanical modes and by the two coupling parameters $\theta_m^2$ and $\eta_m^2$. The parameter $\theta_m^2$ quantifies thermally induced phonon absorption and therefore increases with temperature $T$, whereas $\eta_m^2$ is its zero-temperature counterpart, describing phonon emission. Explicit expressions for $\Phi(t)$, $\theta_m^2$ and $\eta_m^2$ in terms of the exciton--phonon coupling $g_m$ and the phonon occupation number $N_m$ are given in Appendix~\ref{sec:SMmodel}. 

\subsection*{Optimization objective} 

The quantum dot couples to the vibrational modes of the nanopost via the strain generated at the emitter position. Accordingly, we compute the strain at the on-axis emitter for each vibrational eigenmode, since these modes are thermally populated even at cryogenic temperatures. The pyramidal quantum dot experiences a residual biaxial compressive strain, with a hydrostatic component $\varepsilon_{\mathrm{h}} = \varepsilon_{\mathrm{xx}}+\varepsilon_{\mathrm{yy}}+\varepsilon_{\mathrm{zz}}$ and a tetragonal shear component $\varepsilon_{\mathrm{sh}} = 2\varepsilon_{\mathrm{zz}}-\varepsilon_{\mathrm{xx}}-\varepsilon_{\mathrm{yy}}$, both derived from the primary strain components ($z$ being the growth axis of the quantum dot). Together, they modulate the emitter bandgap through the deformation potentials $a$ and $b$ of the quantum-dot material, giving a strain-dependent contribution to the coupling $g_m \propto (a\varepsilon_{\mathrm{h}}+\tfrac{b}{2}\varepsilon_{\mathrm{sh}})/u_m^{\max}$ \cite{artioli_design_2019, FerreiraNeto2024}. In the optimization, this strain response is evaluated at the target eigenfrequency and integrated over a spherical volume $V_{\mathrm{QD}}$ around the quantum dot to avoid a point singularity, yielding
\begin{equation}
\phi_{\text{strain}}(\omega_{\text{res}}) = \frac{1}{\hbar} \int_{V_{\mathrm{QD}}} \frac{1}{u_m^{\max}} \left( a \varepsilon_{\mathrm{h}} + \frac{b}{2} \varepsilon_{\mathrm{sh}} \right) \mathrm{d}V,
\label{eq:objective}
\end{equation}
where $u_m^{\max}$ is the maximum displacement of the target mode $m$ on the top facet and $a$, $b$ are the deformation potentials of the quantum-dot material. The values of these parameters and the corresponding derivation are given in Appendix~\ref{sec:SMobj}. The objective is minimized subject to the two constraints below.

\subsection*{Optical response constraint}

Changes to the nanopost geometry unavoidably affect both its optical and mechanical properties. To ensure that the Purcell-enhanced emission rate entering Eq.~\eqref{eq:indis} does not degrade significantly as the geometry is updated during optimization, the radiated power is constrained to remain above a specified fraction $\alpha$ of that of the reference bare nanopost, expressed as
\begin{equation}
\phi^\text{{EMW}} \geq \alpha \ \phi^{\mathrm{EMW}}_{\mathrm{ref}},
\label{eq:phi_emw}
\end{equation}
with the reference power $\phi^{\mathrm{EMW}}_{\mathrm{ref}}$ given by
\begin{equation}
\phi^{\mathrm{EMW}}_{\mathrm{ref}} = \int \langle \mathbf{S} \rangle \cdot \mathbf{n} \ \mathrm{d}A,
\label{eq:phi_ref_emw}
\end{equation}
where $\langle \mathbf{S} \rangle$ is the temporally averaged Poynting vector, $\mathbf{n}$ is the normal vector, and $A$ is the integration surface around the quantum dot. The radiated power $\phi^{\mathrm{EMW}}$ is the same integral evaluated for the current geometry.

\subsection*{Resonance response constraint}

The mechanical response is evaluated at the resonance frequency of the reference nanopost. Like the change to the optical response, any geometric modification can shift the resonance frequency, so minimizing the objective alone is likely to lead to trivial solutions in which the target mode is merely displaced in frequency rather than suppressed, which lowers the surrogate measure of the apparent coupling. To prevent this behavior, we impose a constraint that, analogously to the optical constraint and its parameter $\alpha$, keeps the global mechanical response above a fraction $\beta$ of that of the reference nanopost
\begin{equation}
{\phi_{\text{resonance}} \geq \beta \ \phi_{\mathrm{ref}}},
\label{eq:mechanical_constraint_1}
\end{equation}
where the strain response measure $\phi_{\mathrm{*}}$ is defined as
\begin{equation}
\phi_{*} = \int_{\Omega_{*}}
\left|\varepsilon_\mathrm{zz}(\omega_{*})\right|^2 \mathrm{d}\Omega_{*},
\end{equation}
where $*\in \{\mathrm{ref},\mathrm{resonance}\}$. Here, $\Omega_{*}$ denotes the integration region of the corresponding geometry.

For all simulations we set $\alpha=\beta=0.8$, a compromise that gives the optimization sufficient freedom to reduce the objective function. For every optimized geometry, the resonance frequency of the target mode is also evaluated before and after shape optimization, to verify that the optimization did not exploit the aforementioned frequency shift. 

\section{Results}
\label{sec:results}
\begin{figure}[ht]
    \centering
    \includegraphics[width=\linewidth]{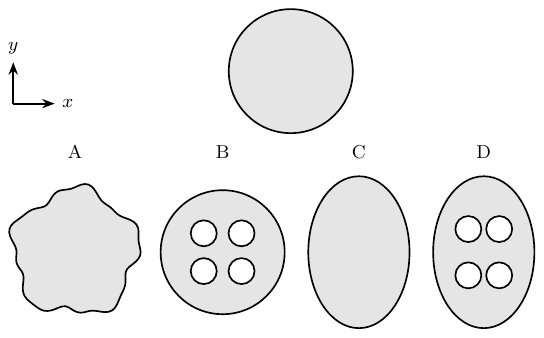}
    \caption{Cross sections of the nanopost geometries investigated in this work (schematic). The reference bare nanopost is shown at the top, while the four design strategies are shown below: (A) the wavy-edge nanopost, (B) the photonic-crystal-fiber-inspired (PCF) nanopost, (C) the elliptical nanopost, and (D) the elliptical PCF nanopost.}
    \label{fig:SOgeo}
\end{figure}

We consider four design strategies, all modifying the cross section of the nanopost: (i) boundary perturbation, (ii) internal inclusions, (iii) symmetry breaking through ellipticity, and (iv) a hybrid elliptical design with inclusions, illustrated in Fig.~\ref{fig:SOgeo}.

\subsection{Wavy-edge nanopost} 
\label{sec:wavyedge}
Motivated by the original cylindrical nanopost design, we begin by considering a GaAs nanopost where only the outer boundary is subject to shape optimization. This configuration, which we will refer to as the \emph{wavy-edge nanopost} (shown in panel A of Fig.~\ref{fig:SOgeo}), represents the simplest implementation of the shape optimization framework and provides a baseline for assessing the effect of boundary perturbations. 

\begin{figure}[ht]
    \centering
    \includegraphics[width=\linewidth]{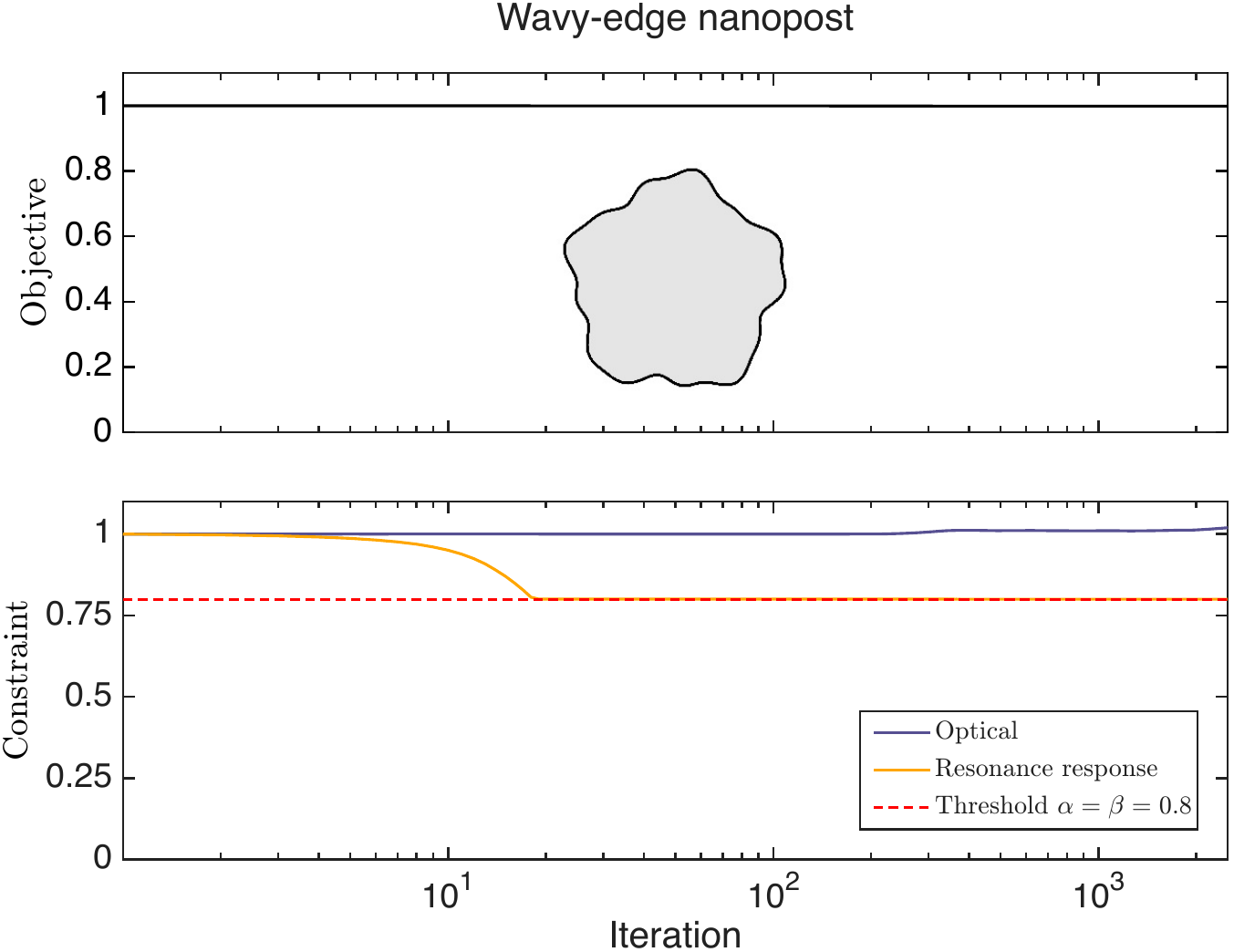}
    \caption{Convergence of the objective function and constraints during optimization of the wavy-edge nanopost. The optimization targets the first longitudinal mode L$_{1}$.}
    \label{fig:SOL1WE}
\end{figure}

For the reference nanopost, the first longitudinal mode L$_{1}$, at $\omega_{\mathrm{L}_1}/2\pi = 2.1852$~GHz, exhibits the largest quantum-dot--phonon coupling and is therefore the target of the optimization. The resulting objective and constraint values are shown in Fig.~\ref{fig:SOL1WE}. Although the optimization reduces the objective function, the improvement is negligible, corresponding to a reduction of approximately 0.1\%. Both the optical and resonance response constraints remain fulfilled throughout the optimization. In fact, the optical power flow is only marginally higher than that of the reference design.

\begin{figure*}[ht]
    \centering
    \includegraphics[width=\linewidth]{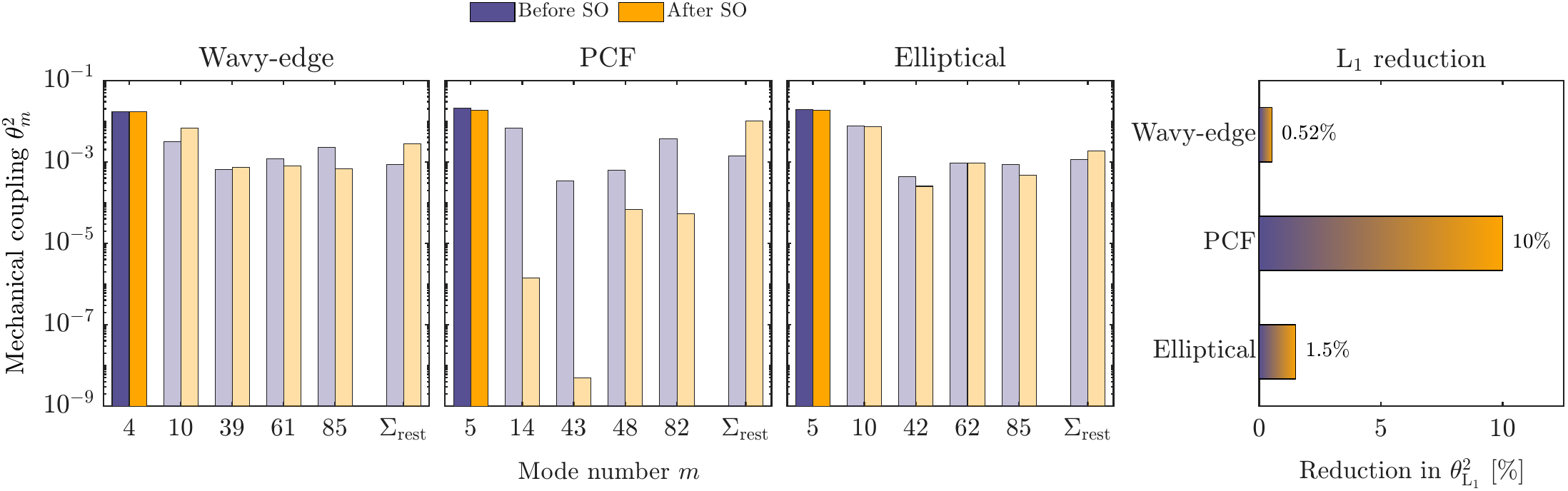}
    \caption{Mechanical coupling parameter $\theta_m^2$ at 4~K for the five most strongly coupled modes among the 101 vibrational modes, before and after shape optimization (SO), for the three investigated geometries. Solid bars indicate the targeted $\mathrm{L}_1$ mode ($m=4$ for the wavy-edge design and $m=5$ for the PCF and elliptical designs). Shaded bars indicate the other four modes and the combined contribution of the remaining 96 modes ($\Sigma_{\mathrm{rest}}$). Right: Percentage reduction in $\theta_{\mathrm{L}_1}^2$ following SO for each geometry.}
    \label{fig:modecoupling1}
\end{figure*}

In terms of the coupling parameter itself, $\theta^2_{\mathrm{L}_{1}}$ (evaluated at an operating temperature $T=4~\mathrm{K}$) is reduced from 0.01717 to 0.01708 after shape optimization (a 0.52\% reduction), demonstrating a minor improvement. The Purcell enhancement factor increases from 4.83 to 4.91. At first glance, it is somewhat surprising that, despite these (be it minor) improvements, the calculated photon indistinguishability actually decreases from 0.977 to 0.974.

To understand this behavior, we evaluate the mechanical coupling parameter $\theta_m^2$ for all 101 vibrational modes before and after shape optimization, as shown in Fig.~\ref{fig:modecoupling1}. The left panel shows the coupling strengths of the five most strongly coupled modes, which may exhibit longitudinal or partially longitudinal character, together with the combined contribution of the remaining 96 modes. The right panel quantifies the reduction in the $\mathrm{L}_1$ coupling for each geometry. In all three geometries, the $\mathrm{L}_1$ mode exhibits the strongest coupling, making it a natural target for optimization. However, shape optimization can also substantially increase the coupling to other modes. For the wavy-edge nanopost, the combined contribution of the remaining 96 modes increases from $8.65\times10^{-4}$ to $2.56\times10^{-3}$, nearly tripling. The coupling parameter of mode $m=10$, whose frequency remains approximately $6.32~\mathrm{GHz}$, also more than doubles, increasing from $3.12\times10^{-3}$ to $6.81\times10^{-3}$. Since all mechanically coupled modes contribute to phonon-induced decoherence, increased coupling to modes beyond the targeted $\mathrm{L}_1$ mode can offset the improvement in its coupling and limit the resulting enhancement in photon indistinguishability. The complete mode-resolved coupling data for the investigated geometries are provided in the SM. 

\subsection{Photonic-crystal-fiber-inspired nanopost}
\label{sec:pcf}

To overcome the limitations of only allowing local perturbations of the outer boundary of the reference nanopost, we introduce internal air holes into the nanopost, inspired by photonic crystal fibers (PCFs) \cite{russell_photonic_2003}, in which periodic air-hole lattices tailor optical band structures. We refer to the resulting GaAs structure, containing four internal air holes, as the \emph{PCF nanopost} (illustrated in panel B of Fig.~\ref{fig:SOgeo}).

Similar periodic structuring has been shown to modify acoustic mode propagation and create phononic bandgaps in PCF geometries \cite{laude_phononic_2005} and in nanowire superlattices \cite{mizuno_acoustic_2012}, as well as to enhance the interaction between sound and light \cite{russell_sonic_2003}, suggesting that internal inclusions may provide a route toward engineering the mechanical environment of the quantum dot. Photonic and phononic band structures have also been engineered simultaneously in optomechanical crystals \cite{alegre_quasi-two-dimensional_2011, safavi-naeini_two-dimensional_2014}, spurring the exploration of similar design strategies in nanoposts. Unlike in conventional PCFs, the aim here is not to create an optical bandgap for light guiding. Rather, the periodic air-hole arrangement is adopted as a geometric design principle to tailor the mechanical vibration spectrum.    

The introduction of internal holes modifies the vibrational eigenmode spectrum and breaks the cylindrical symmetry of the reference nanopost. Prior to optimization, we investigate the dependence of the optical response on the hole radius and identify an optimum at a hole radius of 17.5~nm, corresponding to the maximum power flow for the four-hole geometry, as shown in Fig.~\ref{fig:powerflowPCF} of Appendix~\ref{sec:SMhole}. 

The resulting four-hole PCF nanopost achieves a Purcell factor of 12.7, a 2.6-fold increase over the bare nanopost (4.83). This enhancement could be due to increased electromagnetic confinement at the quantum-dot position, analogous to the extreme-dielectric-confinement (EDC) mechanism reported in dielectric nanophotonic structures \cite{albrechtsen_nanometer-scale_2022, xiong_experimental_2024, xiong_nanolaser_2025}. The corresponding indistinguishability is 0.977, comparable to that of the bare nanopost, showing that internal holes can single-handedly boost the Purcell factor while preserving photon indistinguishability. 

\begin{figure}[b]
    \centering
    \includegraphics[width=\linewidth]{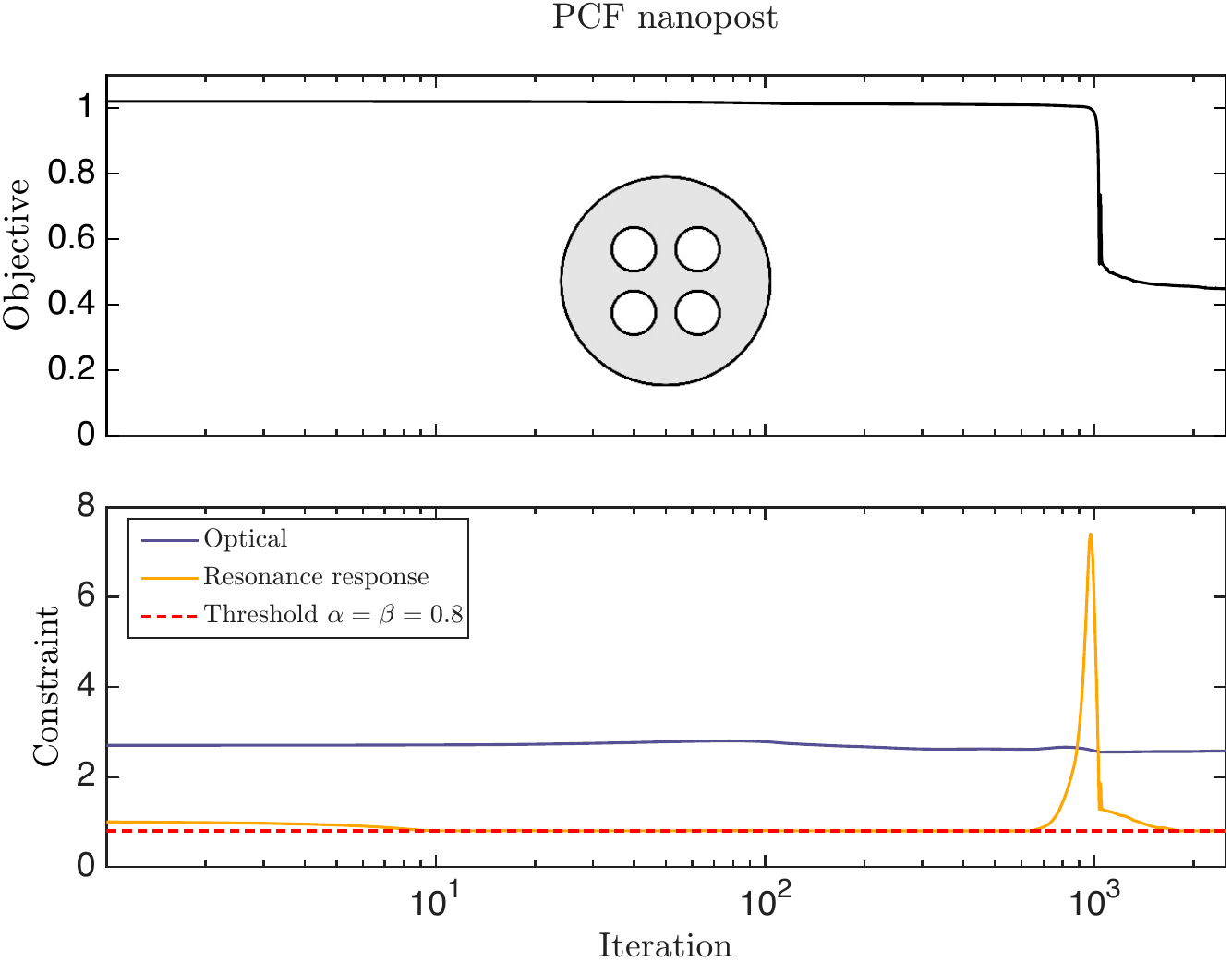}
    \caption{Convergence of the objective function and constraints during optimization of the PCF nanopost. The optimization targets the first longitudinal mode L$_{1}$.}
    \label{fig:SOPCF}
\end{figure}

For the PCF nanopost, the first longitudinal mode has $\omega_{\mathrm{L}_1}/2\pi = 2.1828$~GHz and serves as the optimization target. The objective function is reduced by approximately 55\%, as depicted in Fig.~\ref{fig:SOPCF}, a substantial improvement over the wavy-edge nanopost. At 4~K, the coupling parameter $\theta^2_{\mathrm{L}_1}$ decreases from 0.02097 to 0.01887, while both constraints remain satisfied. Following optimization, the Purcell factor decreases from 12.7 to 12.0 but remains about 2.5 times that of the reference bare nanopost.

The mode spectrum in Fig.~\ref{fig:modecoupling1} shows a substantial reduction of the L$_1$ coupling (mode 5 in the PCF panel, with the reduction quantified in the right panel). Unlike the wavy-edge nanopost, this reduction is not offset by the other modes. The resulting two-photon indistinguishability increases to 0.980 after shape optimization, exceeding both the bare nanopost and the unoptimized PCF geometry. Compared with the bare nanopost, the optimized PCF nanopost achieves a simultaneous enhancement of photon indistinguishability and Purcell factor.

\subsection{Elliptical nanopost} 
\label{sec:ellipse}
The results obtained for the PCF nanopost demonstrate that increasing the geometric degrees of freedom can substantially improve both the optical and mechanical properties of the device. This additional design freedom, however, comes at the cost of increased fabrication complexity. For this reason, we turn to a geometry that features a relatively simple structure while breaking the cylindrical symmetry of the nanopost. Specifically, we replace the circular cross section with an elliptical one, which we refer to as the \emph{elliptical nanopost}, as depicted in panel C of Fig.~\ref{fig:SOgeo}.

\begin{figure}[t]
    \centering
    \includegraphics[width=\linewidth]{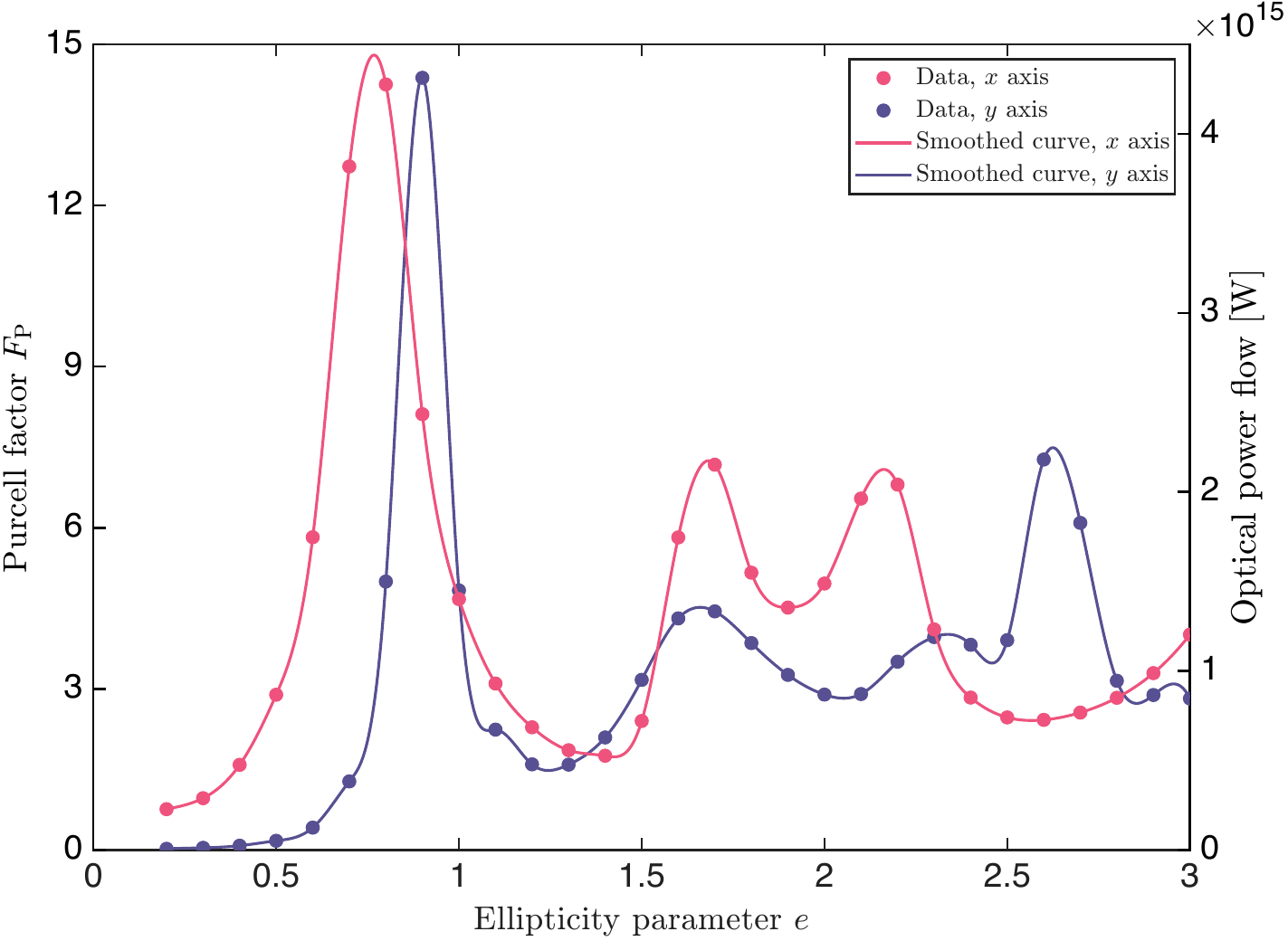}
    \caption{Purcell factor as a function of the ellipticity parameter $e$ for variations of the reference nanopost along the $x$ and $y$ axes, here evaluated for a $y$-polarized dipole. For an $x$-polarized dipole, the two curves interchange.}
    \label{fig:powerflowy}
\end{figure}

Figure~\ref{fig:powerflowy} displays the Purcell factor (and the corresponding optical power flow) as a function of the ellipticity parameter $e$. Starting from the circular nanopost ($e=1$), the geometry is deformed along either the $x$- or $y$-axis while the remaining dimensions are kept fixed. The quantum dot is modeled as a point dipole polarized along the $y$-axis. The ellipticity parameter $e$ is defined as the ratio of the semi-axis along the deformed direction to its value for the circular nanopost, with the other semi-axis kept fixed. Namely, $e<1$ corresponds to a reduced semi-axis, whereas $e>1$ corresponds to an increased semi-axis.

A pronounced increase in power flow is observed for moderately elliptical geometries. For a $y$-polarized dipole, the maxima lie near $e=0.8$ for deformation along the $x$-axis and around $e=0.9$ for deformation along the $y$-axis. At $e=0.9$ along $y$, the Purcell factor increases from 4.83 for the circular reference nanopost to 14.4.

This behavior is likely due primarily to spectral realignment of the optical resonance toward the target wavelength. Ellipticity also lifts the degeneracy of the fundamental optical HE$_{11}$ mode, which in the circular nanopost supports two degenerate, orthogonal polarizations. 
This can modify the overlap between the dipole emitter and the resulting eigenmodes, potentially contributing to the observed Purcell enhancement. Furthermore, the small compression of the nanopost may reduce the effective mode volume and thereby strengthen the light--matter interaction, leading to increased Purcell enhancement. However, the relative contributions of these effects have not been quantified. Similar effects have previously been reported in elliptical micropillars and nanowire-based single-photon sources \cite{munsch_linearly_2012, gur_elliptical_2021}.

\begin{figure}[t]
    \centering
    \includegraphics[width=\linewidth]{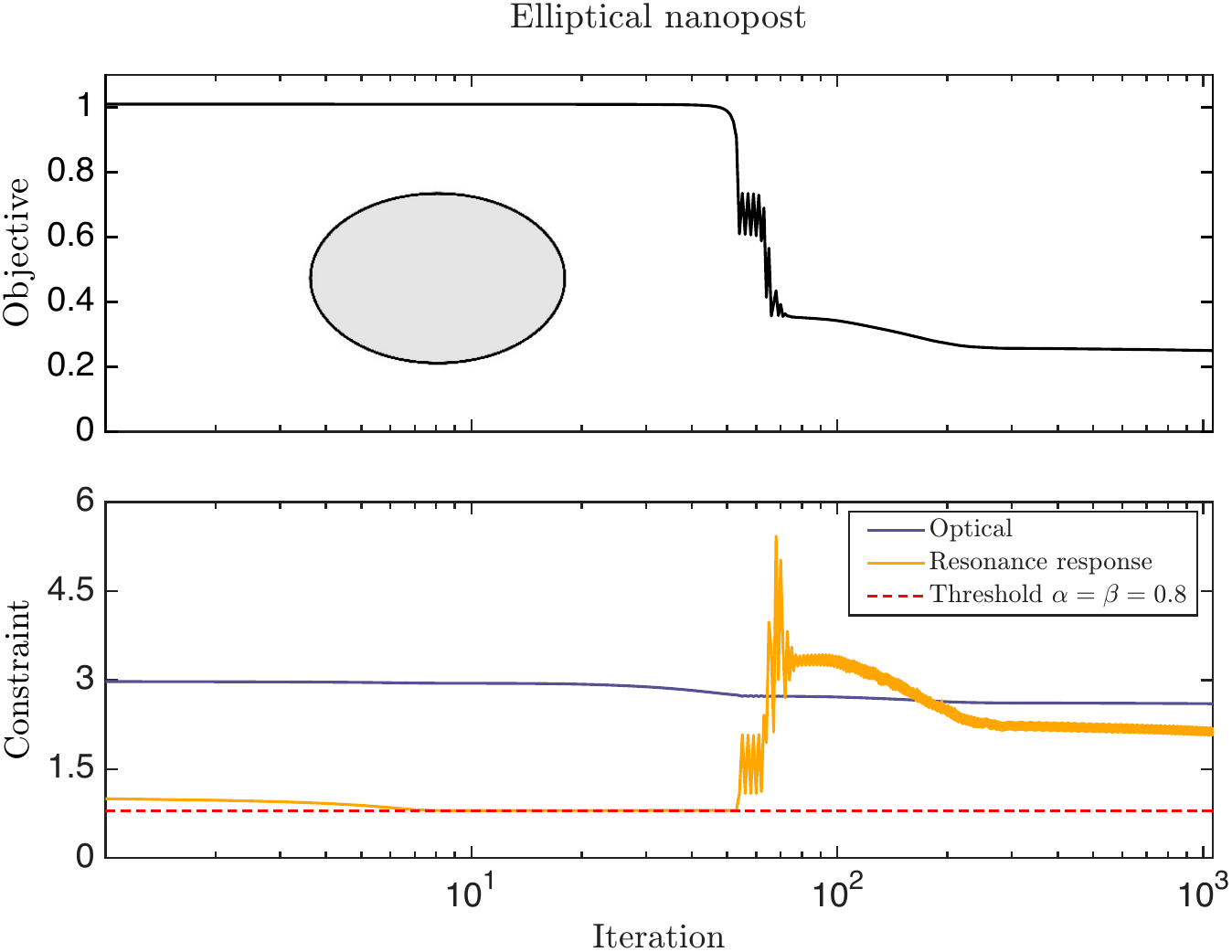}
    \caption{Convergence of the objective function and constraints during optimization of the elliptical nanopost. The optimization targets the first longitudinal mode L$_{1}$.}
    \label{fig:SOellip}
\end{figure}

Motivated by these results, we select a nanopost with ellipticity $e=0.9$ along the $y$-axis, which exhibits a photon indistinguishability of 0.982, the highest among the unoptimized geometries considered, and perform shape optimization. The first longitudinal mode of the elliptical nanopost has $\omega_{\mathrm{L}_1}/2\pi = 2.1843$~GHz and is used as the optimization target. The optimization reduces the objective function by approximately 75\%, as seen in Fig.~\ref{fig:SOellip}, indicating a sizable suppression of the mechanical coupling. The coupling to the L$_{1}$ mode (at 4~K) decreases from 0.01909 to 0.01881. Although the objective function is reduced by approximately 75\%, the coupling to the L$_{1}$ mode decreases by only 1.5\%. This difference arises because the objective measures the strain response, not the quantum-dot–phonon coupling itself. In particular, the latter also depends on the effective mass and zero-point motion of the mechanical mode, which are not explicitly included in the objective. Furthermore, the reduction in the Purcell factor increases the relative weight of the L$_{1}$ mode in the indistinguishability loss (described in Sec.~\ref{sec:discussion}), such that its contribution increases despite the slightly reduced coupling. This illustrates that minimizing the objective does not necessarily translate into a proportional reduction in phonon-induced decoherence.
Despite the resonance response constraint remaining well above the lower bound of 0.8, it exhibits persistent oscillations throughout the optimization. Still, the target resonance frequency does not undergo a significant shift, as verified by the frequency check described in Sec.~\ref{sec:method}.

Following optimization, the Purcell factor decreases from 14.4 to 12.6, while the photon indistinguishability decreases from 0.982 to 0.981. The modal analysis in Fig.~\ref{fig:modecoupling1} again shows a reduced L$_1$ coupling (mode 5 in the elliptical panel).

Overall, symmetry breaking is the most effective strategy examined, combining a 2.6-fold Purcell enhancement with the highest indistinguishability among the optimized geometries in this work.

\subsection{Elliptical PCF nanopost} 
The previous results demonstrate that both internal inclusions and ellipticity can enhance photon indistinguishability. Therefore, we investigate a hybrid geometry that combines these two approaches, the \emph{elliptical PCF nanopost}, an elliptical photonic-crystal-fiber-inspired design (displayed in panel D of Fig.~\ref{fig:SOgeo}). Here, we find near-identical performance to the shape-optimized PCF geometry. The elliptical PCF nanopost results are discussed in Appendix~\ref{sec:SMellipsepcf}. 

\section{Discussion} 
\label{sec:discussion}
We now consider the pros and cons of our optimization scheme in suppressing the coupling to mechanical vibrational modes and the resulting effect on the indistinguishability. First, to isolate the effect of the single-mode optimization, we retain only L$_1$ in Eq.~\eqref{eq:indis} and set $F_{\mathrm{P}}=1$, which removes the influence of the otherwise geometry-dependent Purcell enhancement. As shown in Table~\ref{tab:final3}, the resulting $\mathcal{I}_{\mathrm{L}_{1}}|_{F_{\mathrm{P}}=1}$ is maintained or increased by shape optimization for all geometries. Moreover, L$_1$ has the largest coupling, as shown in Fig.~\ref{fig:modecoupling1}. This confirms L$_1$ as the dominant single-mode contribution to the indistinguishability loss. We also consider $\mathcal{I}|_{F_{\mathrm{P}}=1}$, computed taking into account all modes, and we observe in Table~\ref{tab:final3} a reduction from $\mathcal{I}_{\mathrm{L}_{1}}|_{F_{\mathrm{P}}=1}$ to $\mathcal{I}|_{F_{\mathrm{P}}=1}$, as an indicator of the contribution from the remaining background modes.

\begin{table}[b]
    \centering
    \begin{tabular}{c|c|c|c|c}
    \hline\hline
    \parbox[c]{0.27\columnwidth}{\centering Geometry} &
    \parbox[c]{0.16\columnwidth}{\centering $\mathcal{I}|_{F_{\mathrm{P}}=1}$} &
    \parbox[c]{0.16\columnwidth}{\centering $\mathcal{I}_{\mathrm{L}_{1}}|_{F_{\mathrm{P}}=1}$} &
    \parbox[c]{0.16\columnwidth}{\centering $\theta^2_{\mathrm{L}_{1}}$} &
    \parbox[c]{0.16\columnwidth}{\centering $\mathcal{D}_{\mathrm{L}_{1}}|_{F_{\mathrm{P}}=1}$} \\
    \hline
    \parbox[c]{0.27\columnwidth}{\centering Bare} &
    \parbox[c]{0.16\columnwidth}{\centering 0.9745} &
    \parbox[c]{0.16\columnwidth}{\centering 0.98292} &
    \parbox[c]{0.16\columnwidth}{\centering 0.01717} &
    \parbox[c]{0.16\columnwidth}{\centering 0.01708} \\
    \hline
    \parbox[c]{0.27\columnwidth}{\centering Wavy-edge SO} &
    \parbox[c]{0.16\columnwidth}{\centering 0.9710} &
    \parbox[c]{0.16\columnwidth}{\centering 0.98301} &
    \parbox[c]{0.16\columnwidth}{\centering 0.01708} &
    \parbox[c]{0.16\columnwidth}{\centering 0.01699} \\
    \hline
    \parbox[c]{0.27\columnwidth}{\centering PCF} &
    \parbox[c]{0.16\columnwidth}{\centering 0.9659} &
    \parbox[c]{0.16\columnwidth}{\centering 0.97920} &
    \parbox[c]{0.16\columnwidth}{\centering 0.02097} &
    \parbox[c]{0.16\columnwidth}{\centering 0.02080} \\
    \hline
    \parbox[c]{0.27\columnwidth}{\centering PCF SO} &
    \parbox[c]{0.16\columnwidth}{\centering 0.9706} &
    \parbox[c]{0.16\columnwidth}{\centering 0.98126} &
    \parbox[c]{0.16\columnwidth}{\centering 0.01887} &
    \parbox[c]{0.16\columnwidth}{\centering 0.01874} \\
    \hline
    \parbox[c]{0.27\columnwidth}{\centering Elliptical} &
    \parbox[c]{0.16\columnwidth}{\centering 0.9697} &
    \parbox[c]{0.16\columnwidth}{\centering 0.98104} &
    \parbox[c]{0.16\columnwidth}{\centering 0.01909} &
    \parbox[c]{0.16\columnwidth}{\centering 0.01896} \\
    \hline
    \parbox[c]{0.27\columnwidth}{\centering Elliptical SO} &
    \parbox[c]{0.16\columnwidth}{\centering 0.9702} &
    \parbox[c]{0.16\columnwidth}{\centering 0.98132} &
    \parbox[c]{0.16\columnwidth}{\centering 0.01881} &
    \parbox[c]{0.16\columnwidth}{\centering 0.01868} \\
    \hline\hline
    \end{tabular}
    \caption{Indistinguishability for the different geometries investigated, evaluated at unity Purcell enhancement ($F_{\mathrm{P}} = 1$). Here, $\mathcal{I}|_{F_{\mathrm{P}}=1}$ is the full indistinguishability calculated over all phonon modes, while the subscript L$_1$ denotes quantities restricted to the first longitudinal mode: $\mathcal{I}_{\mathrm{L}_1}|_{F_{\mathrm{P}}=1}$ is the corresponding indistinguishability, $\theta^2_{\mathrm{L}_1}$ the mechanical coupling strength, and $\mathcal{D}_{\mathrm{L}_1}|_{F_{\mathrm{P}}=1} = 1-\mathcal{I}_{\mathrm{L}_1}|_{F_{\mathrm{P}}=1}$ the resulting indistinguishability loss. All quantities are evaluated at $T$ = 4~K.}
    \label{tab:final3}
\end{table}

A central finding of this work, summarized in Fig.~\ref{fig:finalfig} and Tables~\ref{tab:final1} and~\ref{tab:final2} of Appendix~\ref{sec:SMfom}, is that minimizing the coupling to the dominant mechanical mode is not equivalent to maximizing photon indistinguishability. Geometrical modifications that improve optical confinement can alter the phononic landscape of the nanopost and redistribute strain, while structures designed to suppress mechanical coupling can simultaneously affect the optical mode profile, as reflected in the lower Purcell factors after optimization of the PCF and elliptical nanoposts. Reductions in the L$_1$ coupling can therefore be partially or completely offset by increased coupling to other modes, and the Purcell-enhanced emission rate sets how strongly each mode contributes to the loss. 

\begin{figure}[t]
    \centering
    \includegraphics[width=\linewidth]{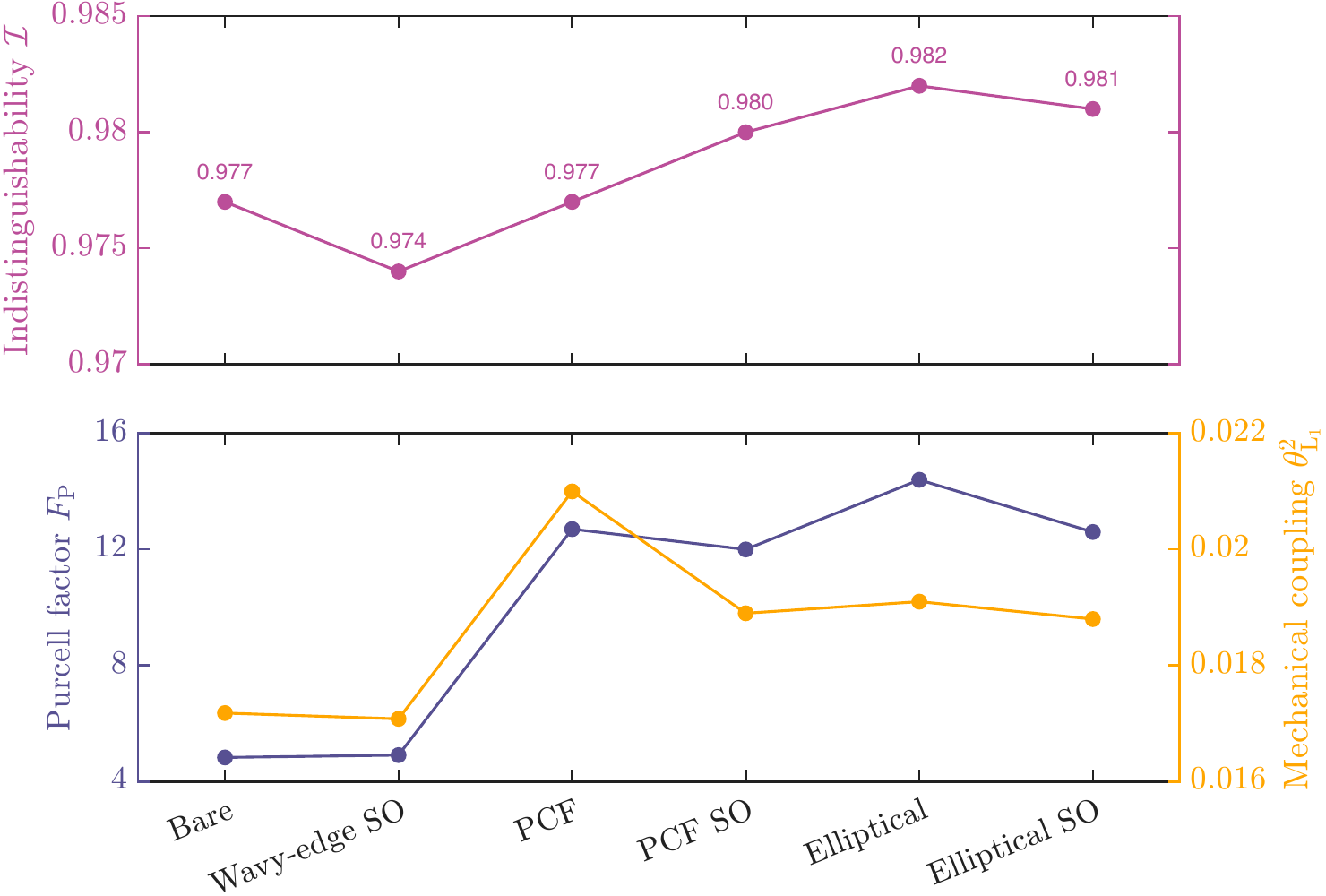}
    \caption{Comparison of the investigated nanopost geometries before and after shape optimization (SO). Top: photon indistinguishability $\mathcal{I}$. Bottom: Purcell factor $F_{\mathrm{P}}$ and coupling to the first longitudinal mode $\theta^2_{\mathrm{L}_1}$. All quantities are evaluated at an operating temperature $T = 4$~K.}
    \label{fig:finalfig}
\end{figure}

To understand why substantial reductions of the optimization objective do not necessarily translate into comparable improvements in indistinguishability, we consider the linearized indistinguishability $\mathcal{I}^{\mathrm{lin}}$ and the linearized indistinguishability loss $\mathcal{D}^{\mathrm{lin}}=1-\mathcal{I}^{\mathrm{lin}}$, using the approximation derived in Appendix~\ref{sec:SMlin}. Note: unless stated otherwise, all reported values of $\mathcal{I}$ are obtained from the full model of Eq.~\eqref{eq:indis}.
The approximation yields a simplified expression for the indistinguishability loss,
$\mathcal{D}^{\mathrm{lin}}$, as a sum of contributions from the individual mechanical modes, each weighted by a factor determined by its frequency and the radiative emission rate, as given in Eq.~\eqref{eq:Dlin}. This reveals an important interplay between the mechanical coupling and the optical emission rate: while reducing the mechanical coupling lowers the indistinguishability loss, increasing the optical emission rate can suppress the contribution from mechanical modes whose frequencies are lower than the emission rate.

In the weak phonon-coupling regime, where the total coupling $A_\mathrm{tot} \ll 1$, and assuming sufficiently high phonon occupation, $N_m\gg1$, the indistinguishability loss $\mathcal{D}=1-\mathcal{I}$ can be approximated by the linearized expression (derived in Appendix~\ref{sec:SMlin}) as
\begin{equation}
\Dlin=\sum_m\theta_m^2\,\wgt_m,\qquad
\wgt_m=\frac{\omega_m^2}{\omega_m^2+\Gamma^2}.
\label{eq:Dlin}
\end{equation}
Each mode contributes through its coupling $\theta_m^2$, multiplied by a weight $\wgt_m$ that depends only on the ratio of the Purcell-enhanced emission rate $\Gamma$ to the mechanical mode angular frequency $\omega_m$. Equation~\eqref{eq:Dlin} is an analytical approximation that shows how the optical and mechanical properties factor into the indistinguishability loss. The weight $\wgt_m$ defines two regimes: (i) for $\Gamma\ll\omega_m$, the phonon sidebands are resolved and the full coupling contributes, so reducing $\theta_m^2$ is the more effective way to lower the loss, whereas (ii) for $\Gamma\gg\omega_m$, the photon is emitted before the phonon phase builds up and the contribution is suppressed as $(\omega_m/\Gamma)^2$, rendering increased Purcell enhancement the more effective approach. The crossover between the two regimes occurs at $\Gamma = \omega_m$, where $\wgt_m = 1/2$. For $\mathrm{L}_1$ ($\omega_{\mathrm{L}_1}/2\pi = 2.185$ GHz), this corresponds to $F_\mathrm{P} \approx 14$. The equivalent spectral cutoff set by $F_\mathrm{P}$ is given in Appendix~\ref{sec:SMlin}.

The bare and wavy-edge nanoposts operate in the regime where the optical emission is slow compared with the mechanical oscillation ($\wgt_{\mathrm{L}_1}\approx0.89$), whereas the PCF and elliptical geometries operate near the crossover ($\wgt_{\mathrm{L}_1}\approx0.5$). Improvements in the optical emission rate (through increased Purcell enhancement) and reductions in mechanical coupling therefore jointly affect the indistinguishability loss and can compensate for each other. Here, specifically, the elliptical nanopost has an 11\% larger $\theta^2_{\mathrm{L}_1}$ than the bare one, yet a 40\% smaller $\mathcal{D}_{\mathrm{L}_1}$, decreasing from 0.01531 to 0.00911 as listed in Table~\ref{tab:V} of Appendix~\ref{sec:SMlin}, owing entirely to the faster emission.

Since $\mathcal{I}$ is close to unity, we instead examine the indistinguishability loss $\mathcal{D}$, which, in the linearized approximation, is directly proportional to the weighted sum of the mechanical coupling contributions, thus making changes in the coupling more directly apparent. For the PCF geometry, a 10\% reduction of $\theta^2_{\mathrm{L}_1}$ (0.02097 to 0.01887) raises $\mathcal{I}_{\mathrm{L}_1}$ from 0.9792 to 0.9813, a 0.2\% change, but reduces $\mathcal{D}_{\mathrm{L}_1}|_{F_{\mathrm{P}}=1}$ by 9.9\%. The corresponding reductions for all three optimized geometries are summarized in Table~\ref{tab:so_reduction}. At $F_{\mathrm{P}}=1$, Eq.~\eqref{eq:Dlin} reads $\Dlin_{\mathrm{L}_1}=0.995\,\theta^2_{\mathrm{L}_1}$ and reproduces Table~\ref{tab:final3} to within 0.3\% for all geometries, as detailed in the right half of Table~\ref{tab:V}.
\begin{table}[ht]
    \centering
    \begin{tabular}{c|c|c}
    \hline\hline
    \parbox[c]{0.27\columnwidth}{\centering Geometry} &
    \parbox[c]{0.31\columnwidth}{\centering $\theta^2_{\mathrm{L}_1}$ reduction} &
    \parbox[c]{0.36\columnwidth}{\centering $\mathcal{D}_{\mathrm{L}_1}|_{F_{\mathrm{P}}=1}$ reduction} \\
    \hline
    \parbox[c]{0.27\columnwidth}{\centering Wavy-edge SO} &
    \parbox[c]{0.31\columnwidth}{\centering 0.52\%} &
    \parbox[c]{0.36\columnwidth}{\centering 0.53\%} \\
    \hline
    \parbox[c]{0.27\columnwidth}{\centering PCF SO} &
    \parbox[c]{0.31\columnwidth}{\centering 10\%} &
    \parbox[c]{0.36\columnwidth}{\centering 9.9\%} \\
    \hline
    \parbox[c]{0.27\columnwidth}{\centering Elliptical SO} &
    \parbox[c]{0.31\columnwidth}{\centering 1.5\%} &
    \parbox[c]{0.36\columnwidth}{\centering 1.5\%} \\
    \hline\hline
    \end{tabular}
    \caption{Effect of shape optimization on the first longitudinal mode L$_1$, relative to the corresponding unoptimized geometry. Shape optimization reduces the mechanical coupling strength $\theta^2_{\mathrm{L}_1}$, which in turn reduces the indistinguishability loss $\mathcal{D}_{\mathrm{L}_1}|_{F_{\mathrm{P}}=1}$. All quantities are evaluated at 4~K.}
    \label{tab:so_reduction}
\end{table}

For L$_1$, Eq.~\eqref{eq:Dlin} differs from the full model of Eq.~\eqref{eq:indis} by merely 0.2\% of the loss, cf.\ Table~\ref{tab:V}. For $k_\mathrm{B}T \gg \hbar\omega_m$, the couplings $\theta_m^2$ increase linearly with temperature, and the loss accordingly follows the same trend, while the weights $\wgt_m$ remain unchanged. Within the validity range of the linearized, high-occupation approximation, the indistinguishability losses scale approximately linearly with temperature, suggesting that the relative performance of the geometries should remain largely unchanged. The error analysis and the validity range of the approximation, including its accuracy up to 10~K, are given in Appendix~\ref{sec:SMlin}. Figure~\ref{fig:indisvstempall} compares the indistinguishability of the optimized geometries and the bare reference nanopost as a function of temperature. Both the PCF and elliptical designs outperform the reference across the investigated range, and at 4~K they reach an indistinguishability of 0.98 or higher, highlighting their suitability for cryogenic quantum-photonic applications.

\begin{figure}[ht]
    \centering
    \includegraphics[width=\linewidth]{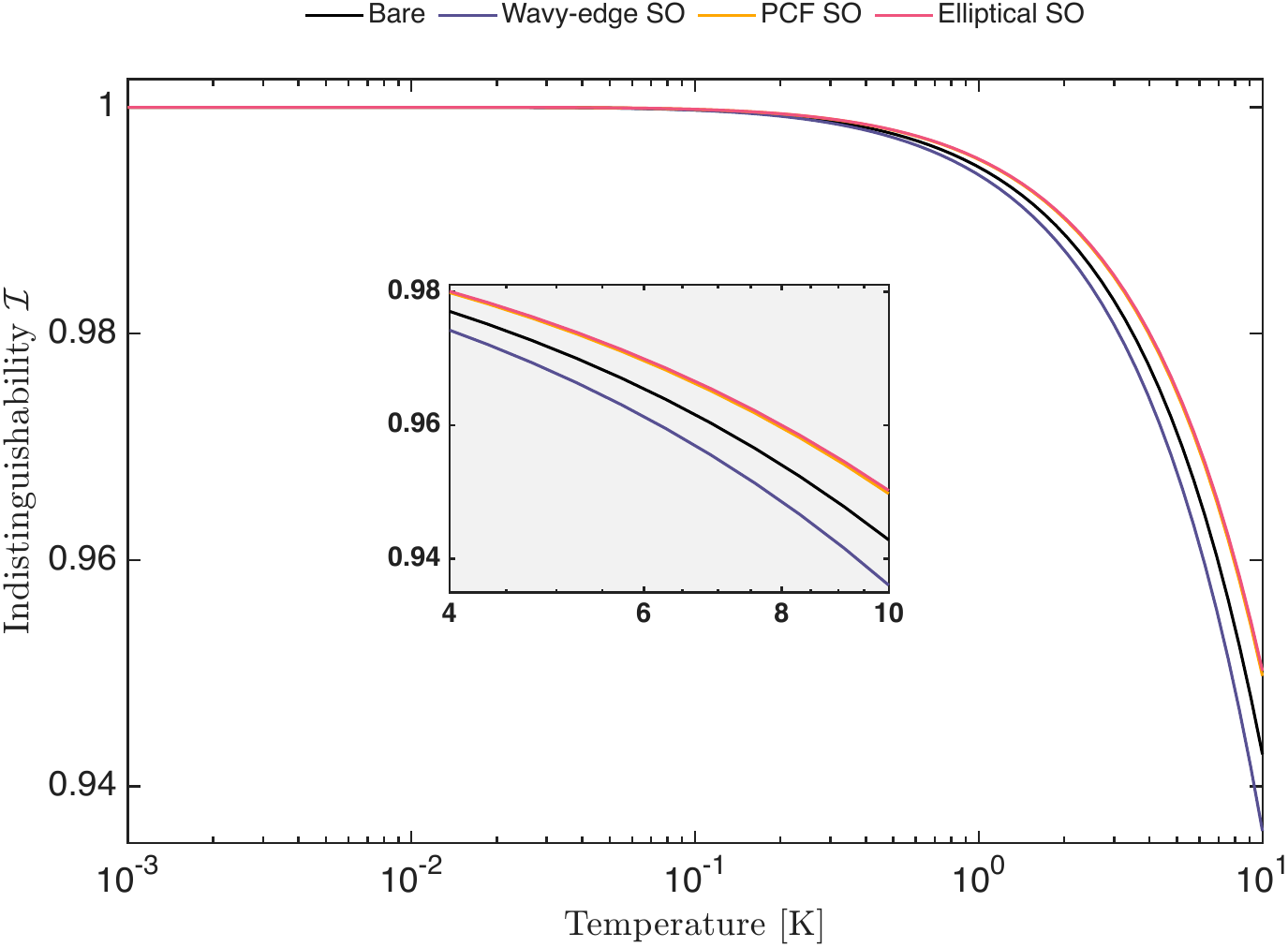}
    \caption{Temperature dependence of the photon indistinguishability for the bare reference nanopost and the optimized geometries: wavy-edge, PCF, and elliptical. The PCF and elliptical geometries nearly coincide, remaining highest throughout, while the wavy-edge geometry lies below the bare reference over the entire range (inset, 4--10~K).}
    \label{fig:indisvstempall}
\end{figure}

Equation~\eqref{eq:Dlin} also exposes two limitations of the present objective. First, the indistinguishability loss is a sum over all mechanical modes, whereas our objective targets only the first longitudinal mode. Indeed, at 4~K, L$_1$ accounts for approximately half to two-thirds of the total indistinguishability loss across the geometries considered, $\mathcal{D}_{\mathrm{L}_1}/\mathcal{D} \approx 0.49$--$0.67$ (cf.\ Table~\ref{tab:final1}), with most of the remainder carried by a few additional modes, as shown in Fig.~S1 of the SM. Resolving the multimode phonon environment was shown to be essential for accurately evaluating the indistinguishability in one-dimensional nanowires of comparable radius~\cite{ferreira_neto_one-dimensional_2024}. Analogously, shape optimization calls for a multimode treatment that reduces the overall coupling to the vibrational modes of interest, which is expected to suppress thermomechanical decoherence and improve the photon indistinguishability. Second, the objective contains neither $F_{\mathrm{P}}$ nor $\omega_m$, both of which enter through $\wgt_m$. For the elliptical nanopost, the decrease of $F_{\mathrm{P}}$ from 14.4 to 12.6 increases $\wgt_{\mathrm{L}_1}$ from 0.48 to 0.54 and outweighs the 1.5\% reduction of $\theta^2_{\mathrm{L}_1}$, so $\mathcal{D}_{\mathrm{L}_1}$ increases from 0.00911 to 0.01022. Further limitations of the objective, namely cross terms between modes and the omitted effective mass, are discussed in Appendix~\ref{sec:SMobj}.

In addition, geometry changes can shift the resonances of non-target modes and lead to mode hybridization. In several cases, large reductions of the objective produced only modest changes in $\mathcal{I}$, suggesting that the implemented objective should be regarded as a first, physically motivated choice rather than a direct measure of indistinguishability. A central outcome of this study is thus that the strain-based $\mathrm{L}_1$ objective is insufficient as a surrogate for photon indistinguishability. Although it reduces coupling to the targeted mode, it does not account for redistribution of coupling among other vibrational modes or for changes in optical emission rates. Future inverse-design approaches could therefore adopt the weighted sum of Eq.~\eqref{eq:Dlin}, or, ideally, optimize $\mathcal{I}$ directly.

Among the investigated designs, the elliptical nanopost is particularly attractive from an experimental perspective. A modest deviation from circular symmetry yields the highest photon indistinguishability obtained in this work while requiring only minor adjustments to existing fabrication processes. In contrast, PCF-inspired geometries offer greater freedom for mechanical engineering but impose more stringent fabrication requirements, including precise control of hole placement, dimensions, and surface roughness. For that reason, the optimized structures should be regarded as promising design guidelines rather than final device prescriptions, as their robustness to fabrication tolerances remains to be assessed. Experimental validation will require optical characterization and direct measurements of photon indistinguishability. Moreover, the present study considers an idealized on-axis emitter position, for which symmetry suppresses coupling to flexural modes. Off-axis emitters are expected to alter the relative modal contributions and constitute an interesting direction for future investigations.

\section{Conclusion}
\label{sec:conclusion}
We have investigated how shape optimization of nanopost single-photon sources can improve photon indistinguishability. While boundary-only perturbations provide limited improvement, symmetry breaking and internal inclusions enable enhanced photon indistinguishability, with the best-performing optimized structures reaching 0.98 or higher at cryogenic temperatures and outperforming the reference bare nanopost.

The optimization reduces the targeted $\mathrm{L}_{1}$ coupling in every geometry. Importantly, minimizing the coupling to a single mechanical mode does not necessarily improve photon indistinguishability, as multiple mechanical modes contribute significantly to the indistinguishability loss. Reshaping the nanopost redistributes the coupling across the mechanical spectrum, highlighting the intrinsically multimode nature of the problem. In the weak-coupling, high-occupation regime, the indistinguishability loss is given by a sum over mechanical modes, each weighted by a function of the ratio between the radiative and phonon time scales. Purcell enhancement and reduced mechanical coupling therefore act as complementary mechanisms, with a crossover at $F_{\mathrm{P}}\approx14$ for $\mathrm{L}_{1}$. Accordingly, the optimized devices reflect the interplay between multimode mechanical decoupling and strong optical confinement. Notably, the highest indistinguishability is achieved through a simple elliptical deformation rather than numerical shape optimization, suggesting that physically motivated geometric modifications can outperform more elaborate optimization strategies when the objective function does not capture the full multimode decoherence process.

Future work should extend the optimization framework to account for the collective contribution of mechanical modes to phonon-induced decoherence, while incorporating fabrication constraints and robustness considerations, alongside experimental validation of the proposed geometries. Ultimately, the inverse design of geometries provides a promising route toward suppressing phonon-induced decoherence in semiconductor quantum-light sources while preserving the optical properties required for scalable quantum photonics. 

\section*{Acknowledgments}
We acknowledge support from the European Research Council (ERC-CoG ``Unity,'' Grant No. 865230), the Independent Research Fund Denmark (Grant No. DFF-9041-00046B), and partial financial support from the NanoPhoton center. 
\section*{Author Declarations}
\subsection*{Conflict of Interest}
The authors declare no conflict of interest. 
\subsection*{Author Contributions}
J.F.N. conceived the study. The shape optimization framework was developed under the supervision of R.E.C. and implemented in COMSOL by C.P.G., who also performed the simulations. C.P.G. analyzed and interpreted the results in discussion with J.F.N. and R.E.C. The manuscript was written by C.P.G. and J.F.N. with feedback from R.E.C., N.G. and E.S., and all authors approved the final version.

\renewcommand{\appendixname}{APPENDIX}
\appendix

\section{\apptitle{Figures of merit by geometry}}\label{sec:SMfom}
This appendix lists the figures of merit of the investigated nanopost geometries before and after shape optimization (SO), evaluated at their respective Purcell factors. Table~\ref{tab:final1} covers the bare, wavy-edge, PCF, and elliptical designs. Table~\ref{tab:final2} covers the elliptical PCF designs D1 and D2.
\begin{table}[H]
    \centering
    \begin{tabular}{c|c|c|c|c}
    \hline\hline
    \parbox[c]{0.27\columnwidth}{\centering Geometry} &
    \parbox[c]{0.13\columnwidth}{\centering $\mathcal{I}$} &
    \parbox[c]{0.13\columnwidth}{\centering $F_{\mathrm{P}}$} &
    \parbox[c]{0.17\columnwidth}{\centering $\theta^2_{\mathrm{L}_1}$} &
    \parbox[c]{0.20\columnwidth}{\centering $\mathcal{D}_{\mathrm{L}_1}/\mathcal{D}$} \\
    \hline
    \parbox[c]{0.27\columnwidth}{\centering Bare} &
    0.977 & 4.83 & 0.01717 & 0.67 \\
    \hline
    \parbox[c]{0.27\columnwidth}{\centering Wavy-edge SO} &
    0.974 & 4.91 & 0.01708 & 0.58 \\
    \hline
    \parbox[c]{0.27\columnwidth}{\centering PCF} &
    0.977 & 12.7 & 0.02097 & 0.49 \\
    \hline
    \parbox[c]{0.27\columnwidth}{\centering PCF SO} &
    0.980 & 12.0 & 0.01887 & 0.54 \\
    \hline
    \parbox[c]{0.27\columnwidth}{\centering Elliptical} &
    0.982 & 14.4 & 0.01909 & 0.51 \\
    \hline
    \parbox[c]{0.27\columnwidth}{\centering Elliptical SO} &
    0.981 & 12.6 & 0.01881 & 0.54 \\
    \hline\hline
    \end{tabular}
    \caption{Photon indistinguishability $\mathcal{I}$,
    Purcell enhancement factor $F_{\mathrm{P}}$,
    coupling to the first longitudinal mode
    $\theta^2_{\mathrm{L}_1}$, and the fraction of the
    total indistinguishability loss ascribed to this mode $\mathcal{D}_{\mathrm{L}_1}/\mathcal{D}$,
    for each investigated geometry, before and after
    shape optimization (SO).
    The losses are evaluated using Eq.~\eqref{eq:indis},
    retaining only L$_1$ for $\mathcal{D}_{\mathrm{L}_1}$
    and all mechanical modes for $\mathcal{D}$.
    All quantities are evaluated at 4~K.}
    \label{tab:final1}
\end{table}
\begin{table}[H]
    \centering
    \begin{tabular}{c|c|c|c}
    \hline\hline
    \parbox[c]{0.23\columnwidth}{\centering Geometry} &
    \parbox[c]{0.23\columnwidth}{\centering $\mathcal{I}$} &
    \parbox[c]{0.23\columnwidth}{\centering $F_{\mathrm{P}}$} &
    \parbox[c]{0.23\columnwidth}{\centering $\theta^2_{\mathrm{L}_{1}}$} \\
    \hline
    \parbox[c]{0.23\columnwidth}{\centering D1} &
    \parbox[c]{0.23\columnwidth}{\centering 0.973} &
    \parbox[c]{0.23\columnwidth}{\centering 13.85} &
    \parbox[c]{0.23\columnwidth}{\centering 0.02050} \\
    \hline
    \parbox[c]{0.23\columnwidth}{\centering D2} &
    \parbox[c]{0.23\columnwidth}{\centering 0.967} &
    \parbox[c]{0.23\columnwidth}{\centering 11.31} &
    \parbox[c]{0.23\columnwidth}{\centering 0.01743} \\
    \hline
    \parbox[c]{0.23\columnwidth}{\centering D1 SO} &
    \parbox[c]{0.23\columnwidth}{\centering 0.980} &
    \parbox[c]{0.23\columnwidth}{\centering 14.65} &
    \parbox[c]{0.23\columnwidth}{\centering 0.02005} \\
    \hline
    \parbox[c]{0.23\columnwidth}{\centering D2 SO} &
    \parbox[c]{0.23\columnwidth}{\centering 0.977} &
    \parbox[c]{0.23\columnwidth}{\centering 11.35} &
    \parbox[c]{0.23\columnwidth}{\centering 0.01711} \\
    \hline\hline
    \end{tabular}
    \caption{Summary of the shape optimization results for the elliptical PCF nanopost with hole radii of 15~nm and 20~nm, corresponding to D1 and D2, respectively. SO denotes the corresponding shape-optimized geometries. All quantities are evaluated at 4~K.}
    \label{tab:final2}
\end{table}

\section{\apptitle{Indistinguishability model}}\label{sec:SMmodel}
In the independent boson model, the phonon propagator entering the coherence function $P(t)=e^{\Phi(t)}$ is \cite{kiraz_quantum-dot_2004, tighineanu_phonon_2018, artioli_design_2019}
\begin{equation}
\Phi(t) = \sum_m \left[-\theta_m^2 \sin^2(\omega_m t / 2) - \eta_m^2 (1 - e^{-i \omega_m t})\right].
\label{eq:phononpropagator}
\end{equation}
The coupling parameters are related by
\begin{equation}
\theta_m^2 = 4\eta_m^2 N_m,
\label{eq:theta}
\end{equation}
with
\begin{equation}
\eta_m^2 = \left(\frac{g_m}{\omega_m}\right)^2,
\label{eq:eta}
\end{equation}
where $g_m$ is the coupling between the quantum dot and mechanical mode $m$, as defined in Appendix~\ref{sec:SMobj}. The thermal occupation of the mode is
\begin{equation}
N_m = \left[ \exp\left( \frac{\hbar \omega_m}{k_{\mathrm{B}} T} \right) - 1 \right]^{-1}.
\label{eq:phononoccupation}
\end{equation}

\section{\apptitle{Objective derivation}}\label{sec:SMobj}
The coupling of the quantum dot to mechanical mode $m$ is the shift of the exciton frequency per unit displacement, multiplied by the zero-point amplitude of the mode \cite{artioli_design_2019, FerreiraNeto2024}
\begin{equation}
g_m = \frac{\partial \omega_{\mathrm{eg}}}{\partial u_m}\, u^{\mathrm{zpf}}_m,
\label{eq:coupling}
\end{equation}
where $u^{\mathrm{zpf}}_m=\sqrt{\hbar/(2m^{\mathrm{eff}}_m\omega_m)}$ is the zero-point amplitude and $m^{\mathrm{eff}}_m$ the effective mass of the mode. Strain shifts the exciton frequency through the deformation potentials \cite{pearson_analytical_2000,vurgaftman_band_2001}. The quantum dot is grown by depositing InAs, but intermixing with the surrounding GaAs during capping turns it into an InGaAs alloy. Following Ref.~\cite{artioli_design_2019}, we assume a nominal composition of In$_{0.5}$Ga$_{0.5}$As and use $a=-7.5$~eV and $b=-1.9$~eV, obtained by linear interpolation between InAs and GaAs \cite{vurgaftman_band_2001,stepanov_large_2016}. Since the eigenmodes are
linear in the displacement, the strain derivatives are given by the eigenmode strain normalized by its maximum displacement \cite{artioli_design_2019}, so that
\begin{equation}
\begin{aligned}
\frac{\partial \omega_{\mathrm{eg}}}{\partial u_m}
&= \frac{1}{\hbar}\left(
a \frac{\partial \varepsilon_{\mathrm{h}}}{\partial u_m}
+ \frac{b}{2} \frac{\partial \varepsilon_{\mathrm{sh}}}{\partial u_m}
\right) \\
&= \frac{1}{\hbar}\left(
a \varepsilon_{\mathrm{h}}
+ \frac{b}{2} \varepsilon_{\mathrm{sh}}
\right)
\frac{1}{u_m^{\max}}.
\end{aligned}
\label{eq:dstrain}
\end{equation}
As $u^{\mathrm{zpf}}_m$ depends only on $\omega_m$ and $m^{\mathrm{eff}}_m$, Eq.~\eqref{eq:dstrain} is the part of $g_m$ that is sensitive to the strain at the quantum dot. We integrate it over a spherical volume \(V_{\mathrm{QD}}\) with a radius of 15~nm centered at the point dipole to obtain a finite-volume measure of the local strain.

For gradient-based optimization, the non-differentiable maximum $u_m^{\max}$ of the displacement over the top facet $A_{\mathrm{top}}$ is approximated by a $p$-norm
\begin{equation}
u_m^{\max} \simeq \left( \frac{1}{A_{\mathrm{top}}} \int_{A_{\mathrm{top}}} |u_m|^p \,\mathrm{d}A \right)^{1/p},
\label{eq:umax}
\end{equation}
with $p=10$ as a compromise between accuracy and stiffness of the optimization problem. The cross-sectional geometry is parameterized by a design field $\xi$ expanded in Lagrange polynomials, whose coefficients are the design variables.

Beyond first order, expanding the exponential in Eq.~\eqref{eq:indis} introduces cross terms between different mechanical modes. The objective also omits the effective mass $m^{\mathrm{eff}}_m$, which enters $g_m$ through the zero-point amplitude $u^{\mathrm{zpf}}_m\propto(m^{\mathrm{eff}}_m\omega_m)^{-1/2}$, so geometry changes that alter $m^{\mathrm{eff}}_m$ can modify $\theta^2_m$ independently of the strain per unit displacement at the quantum dot.

\section{\apptitle{Hole-radius dependence of the PCF nanopost}}\label{sec:SMhole}
\begin{figure}[t]
    \centering
    \includegraphics[width=\linewidth]{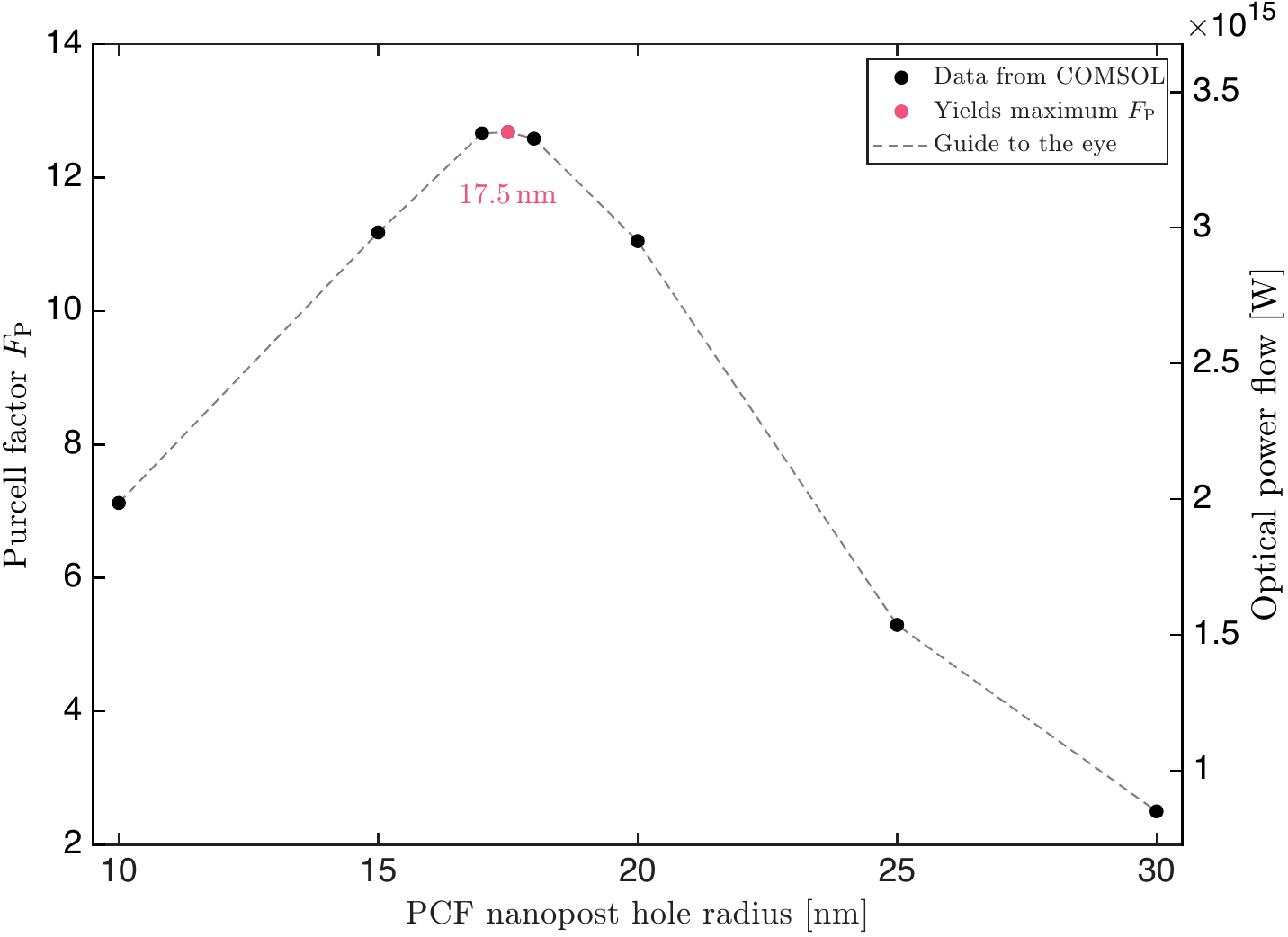}
    \caption{Purcell factor and corresponding optical power flow as a function of hole radius. A radius of 17.5~nm yields the maximum Purcell factor, corresponding to the maximum power flow, and is therefore used for the subsequent shape optimization.}
    \label{fig:powerflowPCF}
\end{figure}

For the PCF nanopost with four holes, the dependence of the optical response on the hole radius is examined. An optimum at a hole radius of 17.5~nm is identified, corresponding to the maximum power flow for the four-hole geometry, as depicted in Fig.~\ref{fig:powerflowPCF}.

\section{\apptitle{Elliptical PCF nanopost}}
\label{sec:SMellipsepcf}
We investigate a hybrid geometry that combines the elliptical and PCF geometries, the \emph{elliptical PCF nanopost}, an elliptical photonic-crystal-fiber-inspired design. The power flow is evaluated as a function of both hole radius and ellipticity, and for each hole radius the geometry yielding the highest power flow is selected for subsequent shape optimization. Two representative geometries are considered here, with hole radii of 15~nm (D1) and 20~nm (D2).

\subsection*{Elliptical PCF nanopost D1}
\label{sec:SMd1}
\begin{figure}[b]
     \centering
     \includegraphics[width=\linewidth]{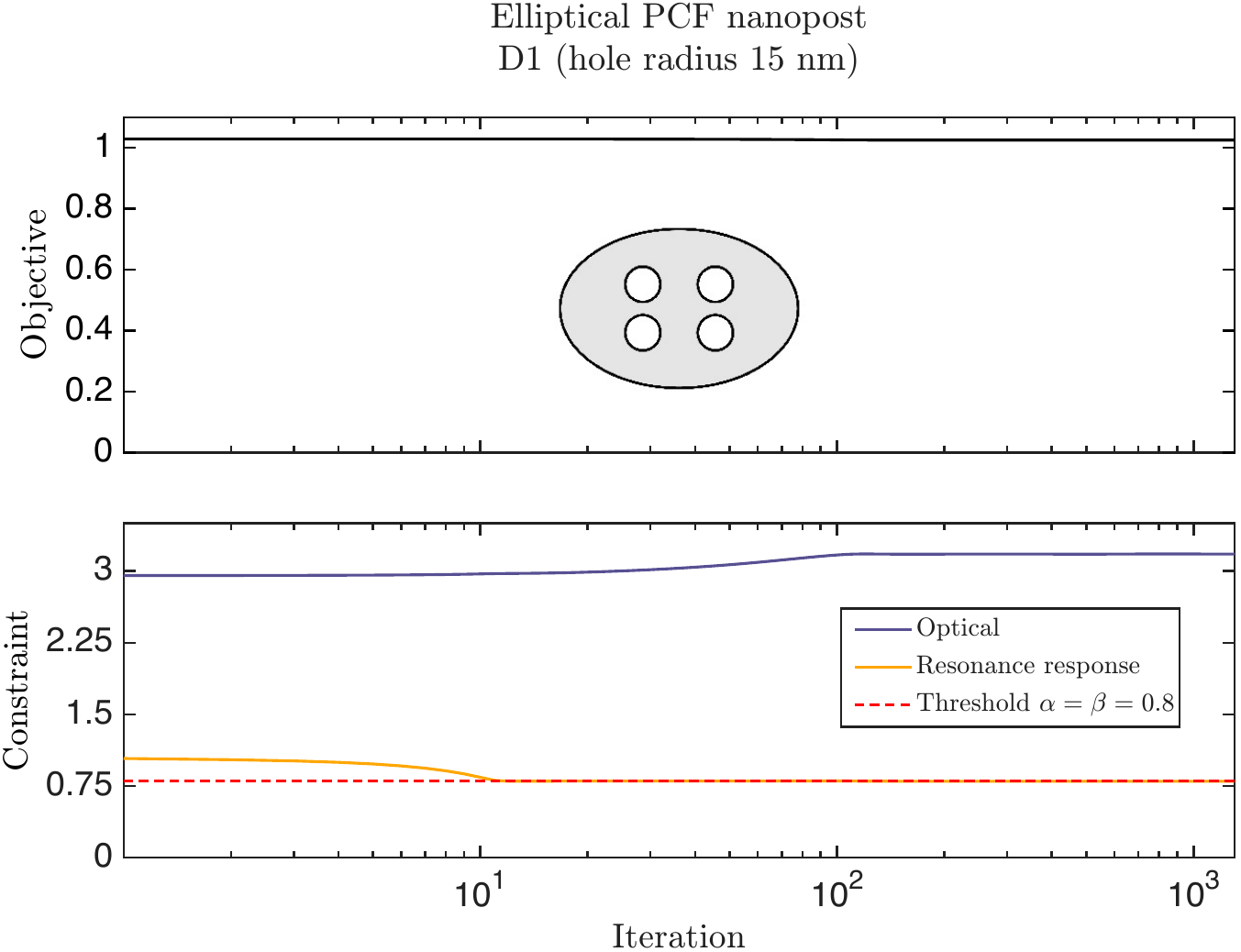}
     \caption{Convergence of the objective function and constraints during optimization of the elliptical PCF D1 nanopost. The optimization targets the first longitudinal mode L$_{1}$.}
     \label{fig:PCFD1}
\end{figure}

For a hole radius of 15~nm, the highest power flow is obtained for an ellipticity of $e=0.9$ along the $y$-axis, where the structure has a Purcell factor of 13.85 prior to shape optimization. Optimization raises the Purcell factor further to 14.65, while the objective function decreases by less than 1\%, as shown in Fig.~\ref{fig:PCFD1}. The photon indistinguishability nonetheless increases from 0.973 to 0.980. Since the L$_1$ coupling is reduced by only 2.2\% ($\theta^2_{\mathrm{L}_1}$ from 0.02050 to 0.02005), this improvement cannot be attributed to L$_1$ alone.

\subsection*{Elliptical PCF nanopost D2}
\label{sec:SMd2}

\begin{figure}[ht]
    \centering
    \includegraphics[width=\linewidth]{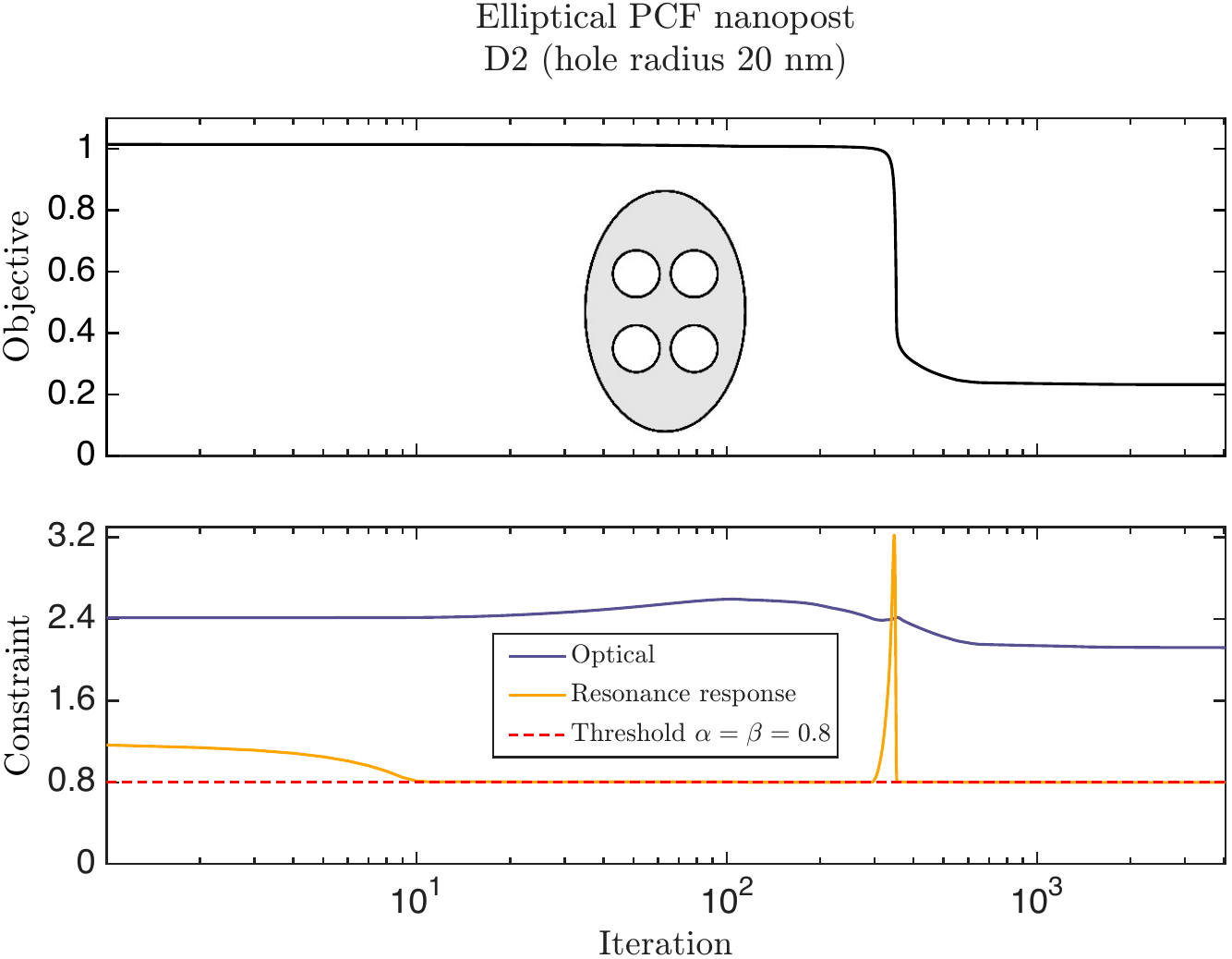}
    \caption{Convergence of the objective function and constraints during optimization of the elliptical PCF D2 nanopost. The optimization targets L$_{1}$.
    }
    \label{fig:PCFD2}
\end{figure}

\begin{figure*}[ht!]
    \centering
    \includegraphics[width=\linewidth]{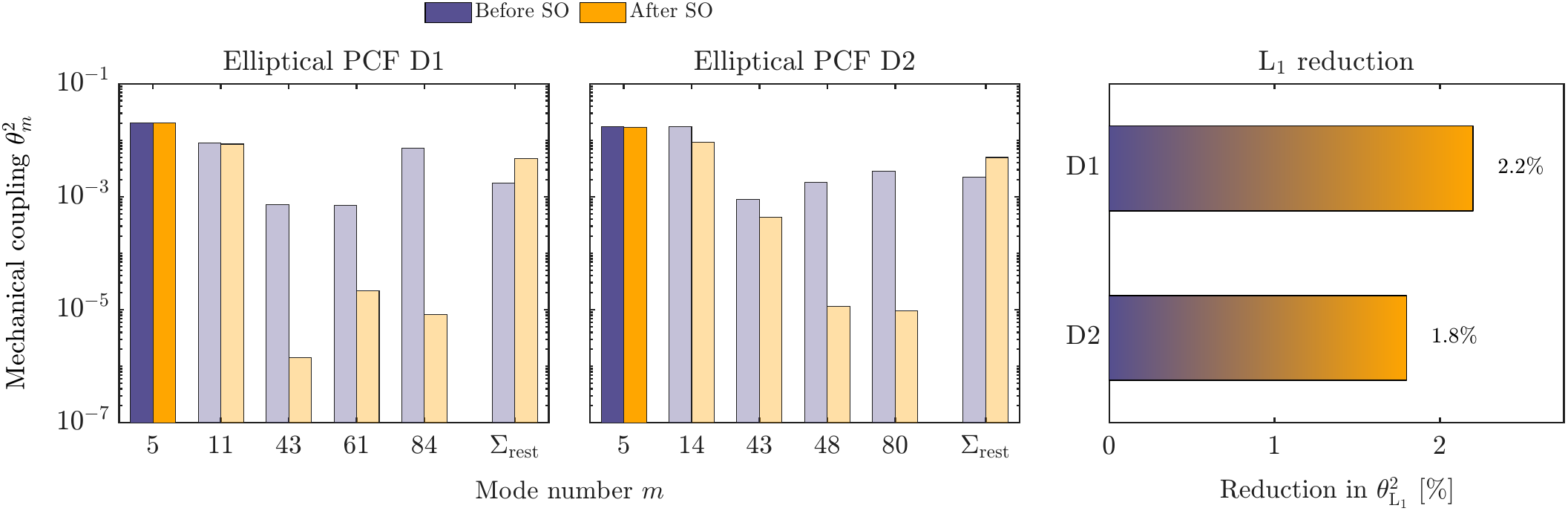}
    \caption{Mechanical coupling parameter $\theta_m^2$ at 4~K for the five most strongly coupled vibrational modes among all 101 modes, before and after shape optimization (SO), for elliptical PCF nanoposts with hole radii of 15 nm (D1) and 20 nm (D2). Solid bars denote the targeted first longitudinal mode $\mathrm{L}_1$ ($m=5$ for both geometries), while shaded bars denote the other four modes and the combined contribution of the remaining 96 modes ($\Sigma_{\mathrm{rest}}$). Right: Percentage reduction in $\theta_{\mathrm{L}_1}^2$ following SO for each geometry.}
    \label{fig:modecoupling2}
\end{figure*}

For a hole radius of 20~nm, the highest power flow is obtained for $e=1.1$ along the $y$-axis, where the structure has a Purcell factor of 11.31 prior to shape optimization. Shape optimization reduces the objective function by approximately 75\%, as shown in Fig.~\ref{fig:PCFD2}, while leaving the Purcell factor essentially unchanged at 11.35. Despite the large reduction of the objective, the L$_1$ coupling is reduced by only 1.8\% ($\theta^2_{\mathrm{L}_1}$ from 0.01743 to 0.01711), and the photon indistinguishability increases from 0.967 to 0.977. The mode-coupling analysis, shown in Fig.~\ref{fig:modecoupling2}, provides a complementary view of the elliptical PCF geometries. As for the other designs, we evaluate $\theta_m^2$ for all 101 vibrational modes, displaying the five largest individual contributions and grouping the remaining 96 modes into a single term. Although shape optimization reduces the coupling to the targeted $\mathrm{L}_1$ mode, it also modifies the coupling to other modes. Their collective contribution therefore remains relevant to the overall indistinguishability, as further illustrated by the corresponding modal
contributions to $\mathcal{D}^{\mathrm{lin}}$ in Fig.~S1 of the SM.

\section{\apptitle{Phonon-limited indistinguishability}}\label{sec:SMlin}

This appendix derives Eq.~\eqref{eq:Dlin}, bounds its error, and tests it against the full model of Eq.~\eqref{eq:indis}. Recall the coherence function $P(t)$ defined in Appendix~\ref{sec:SMmodel}. Its squared modulus is
\begin{equation}
|P(t)|^2 = |e^{\Phi(t)}|^2 = e^{2\operatorname{Re}\Phi(t)}.
\end{equation}
Only the real part of $\Phi(t)$ therefore contributes. The imaginary part, which stems from the phase factor $e^{-i\omega_m t}$ in the emission term, drops out. Using $\mathrm{Re}\,[1-e^{-i\omega t}]=1-\cos\omega t$ and $\sin^2(x/2)=(1-\cos x)/2$, we obtain
\begin{equation}
  2\,\mathrm{Re}\,\Phi(t)=-\sum_m\bigl(\theta_m^2+2\eta_m^2\bigr)\bigl(1-\cos\omega_m t\bigr).
\end{equation}
We then write
\begin{equation}
|P(t)|^2=e^{-f(t)},
\label{eq:P2}
\end{equation}
with
\begin{equation}
f(t)=\sum_mA_m\bigl(1-\cos\omega_mt\bigr),\qquad A_m=\theta_m^2+2\eta_m^2.
\label{eq:f}
\end{equation}
Since $0\le1-\cos\omega_mt\le2$, the exponent is bounded by
\begin{equation}
0\le f(t)\le2A_\mathrm{tot},
\label{eq:fbound}
\end{equation}
where $A_\mathrm{tot}=\sum_mA_m$. Defining the emission-time average
\begin{equation}
\langle g\rangle\equiv\Gamma\int_0^\infty e^{-\Gamma t}\,g(t)\,\mathrm{d}t,
\end{equation}
the indistinguishability loss $\mathcal{D}=1-\mathcal{I}$ is exactly
\begin{equation}
\mathcal{D}=\bigl\langle1-e^{-f}\bigr\rangle.
\label{eq:Dexact}
\end{equation}

For sufficiently small total coupling, $A_\mathrm{tot} = \sum_m(\theta_m^2 + 2\eta_m^2) \ll 1$, we work to first order and use the expansion $1-e^{-f}=f+\mathcal{O}(f^2)$, neglecting second-order terms, including products $A_mA_n$ that couple different modes. Thus, $\mathcal{D}\simeq\langle f\rangle$. By linearity, $\langle f\rangle$ is a sum of single-mode averages. These follow from $\int_0^\infty e^{-\Gamma t}e^{i\omega t}\,\mathrm{d}t=1/(\Gamma-i\omega)$, whose real part, multiplied by $\Gamma$, gives
\begin{equation}
\langle\cos\omega t\rangle=\frac{\Gamma^2}{\Gamma^2+\omega^2},
\end{equation}
so that $\langle1-\cos\omega_mt\rangle=\wgt_m$, with $\wgt_m$ the weight of Eq.~\eqref{eq:Dlin}, and
\begin{equation}
\langle f\rangle=\sum_mA_m\,\wgt_m.
\label{eq:DAzeta}
\end{equation}
To bring this to the form of Eq.~\eqref{eq:Dlin}, we combine Eqs.~\eqref{eq:f} and \eqref{eq:theta} to obtain
\begin{equation}
A_m=\theta_m^2\Bigl(1+\frac{1}{2N_m}\Bigr),
\label{eq:Am}
\end{equation}
so that Eq.~\eqref{eq:DAzeta} naturally splits into thermal and zero-point contributions
\begin{equation}
\langle f\rangle=\underbrace{\sum_m\theta_m^2\,\wgt_m}_{\Dlin}+\underbrace{\sum_m\frac{\theta_m^2}{2N_m}\,\wgt_m}_{\Dzp}.  
\label{eq:Dzp}
\end{equation}

For $N_m\gg1$ ($\hbar\omega_m\ll k_{\mathrm{B}}T$), the correction $\Dzp$ is dropped, which leaves $\Dlin$ of Eq.~\eqref{eq:Dlin}. For $\hbar\omega_m\ll k_\mathrm{B}T$, the zero-point term is small (1.3\% for L$_1$ at 4~K, where $N_{\mathrm{L_1}}=37.6$). This requires $T\gg\hbar\omega_m/k_\mathrm{B}$ ($\approx0.1$~K for L$_1$), since at $T\sim\hbar\omega_m/k_\mathrm{B}$ the neglected term is of order one.

The error of the first-order approximation follows from the bound on $f$. For $f\ge0$, we have $f-f^2/2\le1-e^{-f}\le f$, where $f^2/2\le A_\mathrm{tot}f$ by Eq.~\eqref{eq:fbound}. Hence
\begin{equation}
(1-A_\mathrm{tot})f\le1-e^{-f}\le f,
\end{equation}
and averaging with Eq.~\eqref{eq:Dexact} yields
\begin{equation}
(1-A_\mathrm{tot})\langle f\rangle\le\mathcal{D}\le\langle f\rangle.
\label{eq:Dbound}
\end{equation}

\begin{table*}[ht]
    \centering
    \small
    \setlength{\tabcolsep}{4pt}
    \renewcommand{\arraystretch}{1.1}
    \begin{tabular}{c|c|c|c|c|c|c|c}
    \hline\hline
    & \multicolumn{4}{c|}{Actual $F_\mathrm{P}$}
    & \multicolumn{3}{c}{$F_\mathrm{P}=1$} \\
    \hline
    \parbox[c]{0.12\textwidth}{\centering Geometry}
    & $F_\mathrm{P}$
    & $\wgt_{\mathrm{L}_1}$
    & $\Dlin_{\mathrm{L}_1}$
    & $\mathcal{D}_{\mathrm{L}_1}$
    & $\theta^2_{\mathrm{L}_1}$
    & $\Dlin_{\mathrm{L}_1}$
    & $\mathcal{D}_{\mathrm{L}_1}$ \\
    \hline
    \parbox[c]{0.12\textwidth}{\centering Bare}
    & 4.83 & 0.890 & 0.01531 & 0.01531 & 0.01717 & 0.01708 & 0.01708 \\
    \hline
    \parbox[c]{0.12\textwidth}{\centering Wavy-edge SO}
    & 4.91 & 0.887 & 0.01516 & 0.01517 & 0.01708 & 0.01699 & 0.01699 \\
    \hline
    \parbox[c]{0.12\textwidth}{\centering PCF}
    & 12.7 & 0.539 & 0.01132 & 0.01132 & 0.02097 & 0.02086 & 0.02080 \\
    \hline
    \parbox[c]{0.12\textwidth}{\centering PCF SO}
    & 12.0 & 0.567 & 0.01071 & 0.01073 & 0.01887 & 0.01877 & 0.01874 \\
    \hline
    \parbox[c]{0.12\textwidth}{\centering Elliptical}
    & 14.4 & 0.476 & 0.00909 & 0.00911 & 0.01909 & 0.01899 & 0.01896 \\
    \hline
    \parbox[c]{0.12\textwidth}{\centering Elliptical SO}
    & 12.6 & 0.543 & 0.01020 & 0.01022 & 0.01881 & 0.01871 & 0.01868 \\
    \hline\hline
    \end{tabular}
    \caption{Linearized L$_1$ loss $\Dlin_{\mathrm{L}_1}=\wgt_{\mathrm{L}_1}\theta^2_{\mathrm{L}_1}$ against the L$_1$-only loss $\mathcal{D}_{\mathrm{L}_1}$ of the full model, Eq.~\eqref{eq:indis}, at 4~K. Left: evaluated at the actual Purcell factors of each geometry (Table~\ref{tab:final1}). Right: evaluated at unity Purcell factor, $F_\mathrm{P}=1$, where $\wgt_{\mathrm{L}_1}=0.995$ for all geometries (Table~\ref{tab:final3}).}
    \label{tab:V}
\end{table*}

The first-order loss $\langle f\rangle$ therefore never underestimates $\mathcal{D}$ and exceeds it by at most a fraction $A_\mathrm{tot}$ of $\langle f\rangle$. The linearized loss $\Dlin$ lies below $\langle f\rangle$ by the zero-point correction $\Dzp$, so it may lie on either side of $\mathcal{D}$. The bound of Eq.~\eqref{eq:Dbound} consequently holds strictly for $\langle f\rangle$ and only approximately for $\Dlin$. For $k_\mathrm{B}T\gg\hbar\omega_m$, all $A_m$ scale approximately linearly with $T$, and so does the bound. At $F_\mathrm{P}=1$ all weights satisfy $\wgt_m\simeq1$, so $A_\mathrm{tot}\simeq\langle f\rangle\approx1-\mathcal{I}|_{F_\mathrm{P}=1}\approx0.03$ at 4~K for all geometries, cf.\ Table~\ref{tab:final3}. Scaling with $T$, this gives $A_\mathrm{tot}\approx0.08$ at 10~K, the upper end of the range in Fig.~\ref{fig:indisvstempall}, so the approximation remains accurate to within roughly 10\% of the loss over the whole range considered.

The weight $\wgt_m$ equals $1/2$ at $\Gamma=\omega_m$, i.e., at $F_\mathrm{P}=\omega_m/\Gamma_\mathrm{Bulk}$. For L$_1$, $\omega_{\mathrm{L}_1}/2\pi=2.185$~GHz and $\Gamma_\mathrm{Bulk}/2\pi=1/(2\pi\tau_\mathrm{Bulk})\approx159$~MHz, so this crossover lies at $F_\mathrm{P}=\omega_{\mathrm{L}_1}/\Gamma_\mathrm{Bulk}\approx14$. Equivalently, $F_\mathrm{P}\approx12$--$14$ sets a spectral cutoff $\Gamma/2\pi\approx2$~GHz, and modes with frequencies below this cutoff are progressively suppressed.

Finally, the left half of Table~\ref{tab:V} compares the linearized L$_1$ loss $\Dlin_{\mathrm{L}_1}=\theta^2_{\mathrm{L}_1}\wgt_{\mathrm{L}_1}$ with the L$_1$-only loss $\mathcal{D}_{\mathrm{L}_1}$ obtained from Eq.~\eqref{eq:indis} at 4~K, using the actual $F_\mathrm{P}$ of each geometry, as listed in Table~\ref{tab:final1}. The two agree to about 0.2\% for all geometries. Since $\wgt_{\mathrm{L}_1}$ ranges from 0.89 to 0.48, this tests the weight as well as the mechanical coupling $\theta^2_{\mathrm{L}_1}$. The agreement is closer than the 1.3\% zero-point term neglected in Eq.~\eqref{eq:Dlin} would suggest, because truncating $1-e^{-f}$ overestimates the loss, whereas dropping the zero-point term underestimates it. The right half of Table~\ref{tab:V} repeats the comparison at $F_\mathrm{P}=1$, where $\wgt_{\mathrm{L}_1}=0.995$, against $\mathcal{D}_{\mathrm{L}_1}|_{F_\mathrm{P}=1}$ from Table~\ref{tab:final3}. Here, the weight is essentially unity, so this comparison tests only how the loss depends on $\theta^2_{\mathrm{L}_1}$. The two agree to within 0.3\%, with the largest deviation for the PCF geometry (0.02086 versus 0.02080). The residual is the net of two opposing errors: truncating $1-e^{-f}$ overestimates the loss by $\approx3A_{\mathrm{L}_1}/4$ (1.3--1.6\%), while dropping the zero-point term underestimates it by $\approx1.3\%$. The error bound of Eq.~\eqref{eq:Dbound} grows linearly with $T$, so the accuracy of Eq.~\eqref{eq:Dlin} decreases with increasing temperature. Conversely, Eq.~\eqref{eq:Dlin} fails for $T\lesssim\hbar\omega_m/k_{\mathrm{B}}$, as discussed above, although the loss is already negligible at these temperatures.

\FloatBarrier
\bibliography{main}
\label{mainend}

\end{document}